\documentclass[sigplan,10pt,nonacm]{acmart}
\makeatletter
\def\@affiliationfont{\footnotesize}
\makeatother

\usepackage{graphicx}
\usepackage{booktabs}
\usepackage{xspace}
\usepackage{amsmath}
\usepackage{listings}
\usepackage{subcaption}
\usepackage[capitalize]{cleveref}
\usepackage{enumitem}
\usepackage{siunitx}

\usepackage{algorithmicx}
\usepackage{algpseudocode}
\usepackage{algorithm}

\usepackage{tabularx}
\usepackage{makecell}
\usepackage{ragged2e}

\usepackage{multirow}
\usepackage{tikz}
\usetikzlibrary{arrows.meta,positioning,fit,calc}

\definecolor{taukw}{RGB}{0,90,160}
\definecolor{taucmt}{RGB}{95,105,115}
\definecolor{taubg}{RGB}{248,249,251}
\definecolor{tauborder}{RGB}{215,220,228}

\definecolor{vscbg}{RGB}{250,250,251}
\definecolor{vscborder}{RGB}{216,220,226}
\definecolor{vsctext}{RGB}{31,35,40}
\definecolor{vscnum}{RGB}{133,138,146}
\definecolor{vsckw}{RGB}{175,0,219}
\definecolor{vscdec}{RGB}{0,92,197}
\definecolor{vsctype}{RGB}{38,127,153}
\definecolor{vscfn}{RGB}{121,94,38}
\definecolor{vsctime}{RGB}{109,40,217}
\definecolor{vscstr}{RGB}{163,21,21}
\definecolor{vsccmt}{RGB}{0,128,0}

\lstdefinestyle{taustyle}{
  language=Python,
  basicstyle=\ttfamily\scriptsize\color{vsctext},
  backgroundcolor=\color{vscbg},
  frame=single,
  framerule=0.5pt,
  rulecolor=\color{vscborder},
  framesep=3pt,
  numbers=left,
  numberstyle=\tiny\ttfamily\color{vscnum},
  numbersep=6pt,
  xleftmargin=13pt,
  framexleftmargin=11pt,
  xrightmargin=3pt,
  aboveskip=5pt,
  belowskip=4pt,
  columns=fullflexible,
  keepspaces=true,
  showstringspaces=false,
  breaklines=false,
  commentstyle=\color{vsccmt}\itshape,
  stringstyle=\color{vscstr},
  alsoletter={@},
  deletekeywords={max,range},
  keywordstyle=[1]\color{vsckw}\bfseries,
  keywords=[1]{def,for,in,while,if,else,break,return,lambda,True,False,None,range},
  keywordstyle=[2]\color{vsctype},
  keywords=[2]{Tile,Tensor,Const,State,Pool,ResourcePool,ContentionRule,SearchSpace,Choice,DeviceMesh,dense,singleton,paged,ragged,ring,grouped},
  keywordstyle=[3]\color{vscdec}\bfseries,
  keywords=[3]{@timely,timely,func,flow,schedule,hardware},
  keywordstyle=[4]\color{vscfn},
  keywords=[4]{load,store,submit,sample,emit,release,attn,all_reduce,copy,req_prompt,slice},
  keywordstyle=[5]\color{vsctime}\bfseries,
  keywords=[5]{Time,timeof,end,domain,at,T,NB,II,LEAD,max}
}

\newcommand{\project}{TimelyRT\xspace}

\newcommand{\KVC}{KV Cache\xspace}

\providecommand{\llbracket}{[\![}
\providecommand{\rrbracket}{]\!]}

\begin{document}

\title{\project: Compiling LLM Serving Engines with Explicit Time}
\author{Zhuohang Bian}
\affiliation{
  \institution{Peking University}
  \country{}
}
\email{zhbian26@stu.pku.edu.cn}

\author{Xuxiao Yang}
\affiliation{
  \institution{Peking University}
  \country{}
}
\email{valinor@stu.pku.edu.cn}

\author{Zhuoran Li}
\affiliation{
  \institution{Peking University}
  \country{}
}
\email{zhuoranli@stu.pku.edu.cn}

\author{Ruiyang Ma}
\affiliation{
  \institution{Peking University}
  \country{}
}
\email{ruiyang@stu.pku.edu.cn}

\author{Teng Ma}
\affiliation{
  \institution{Independent Researcher}
  \country{}
}
\email{stmatengss@gmail.com}

\author{Zhe Zhou}
\affiliation{
  \institution{Peking University}
  \country{}
}
\email{zhouzhe956@pku.edu.cn}

\author{Youwei Zhuo}
\affiliation{
  \institution{Peking University}
  \country{}
}
\email{youwei@pku.edu.cn}

\renewcommand{\shortauthors}{Bian et al.}

\begin{abstract}
Large language model (LLM) serving performance depends jointly on model architecture, inference method, and hardware.
General-purpose frameworks split a host scheduler from a model runner behind a fixed boundary, adding cross-layer porting effort, hybrid-state waste, and GPU resource conflicts.
Stateless graph compilers and kernel languages optimize only within single steps or individual kernels, leaving state lifecycles and cross-stream timing in handwritten host code.

We present \project, a compiler for programming bespoke LLM serving engines from modular model, method, and hardware specifications.
Above individual operators, the \emph{Timely} language pairs single-request math and per-axis state formats with explicit logical time ($t$), checked statically for well-formedness across readiness, slice safety, and deadlock freedom.
Over a unified intermediate representation (\project IR), \project removes the scheduler-runner split by co-generating a single-table host runtime and fused kernels.
From $t$ and hardware rules, the compiler derives buffer lifetimes and stream events while co-optimizing memory, compute partitions, and batch schedules.
Across dense, mixture-of-experts (MoE), and hybrid models, \project compiles engines from 113--150 lines of Timely in 13--23\,s (23--55$\times$ less porting code), achieving up to 1.85$\times$ higher throughput and 7.6$\times$ lower p95 latency than vLLM and SGLang.

\end{abstract}

\maketitle

\section{Introduction}
\label{sec:intro}

Large language model (LLM) serving performance depends jointly on the model architecture, the inference method, and the target hardware.
At every step, host scheduling and state management govern how device kernels, persistent states, and collectives contend for GPU streaming multiprocessors (SMs), high-bandwidth memory (HBM), and interconnect links.
Changing any of these dimensions shifts which resource dominates, whether matrix compute on dense models, host synchronization and collectives on sparse mixture-of-experts (MoE) models, or HBM capacity on long-context hybrid models.
Peak efficiency therefore requires jointly specializing host control, state layouts, and GPU execution for each target deployment.

\begin{figure}[t]
\centering
\includegraphics[width=\columnwidth]{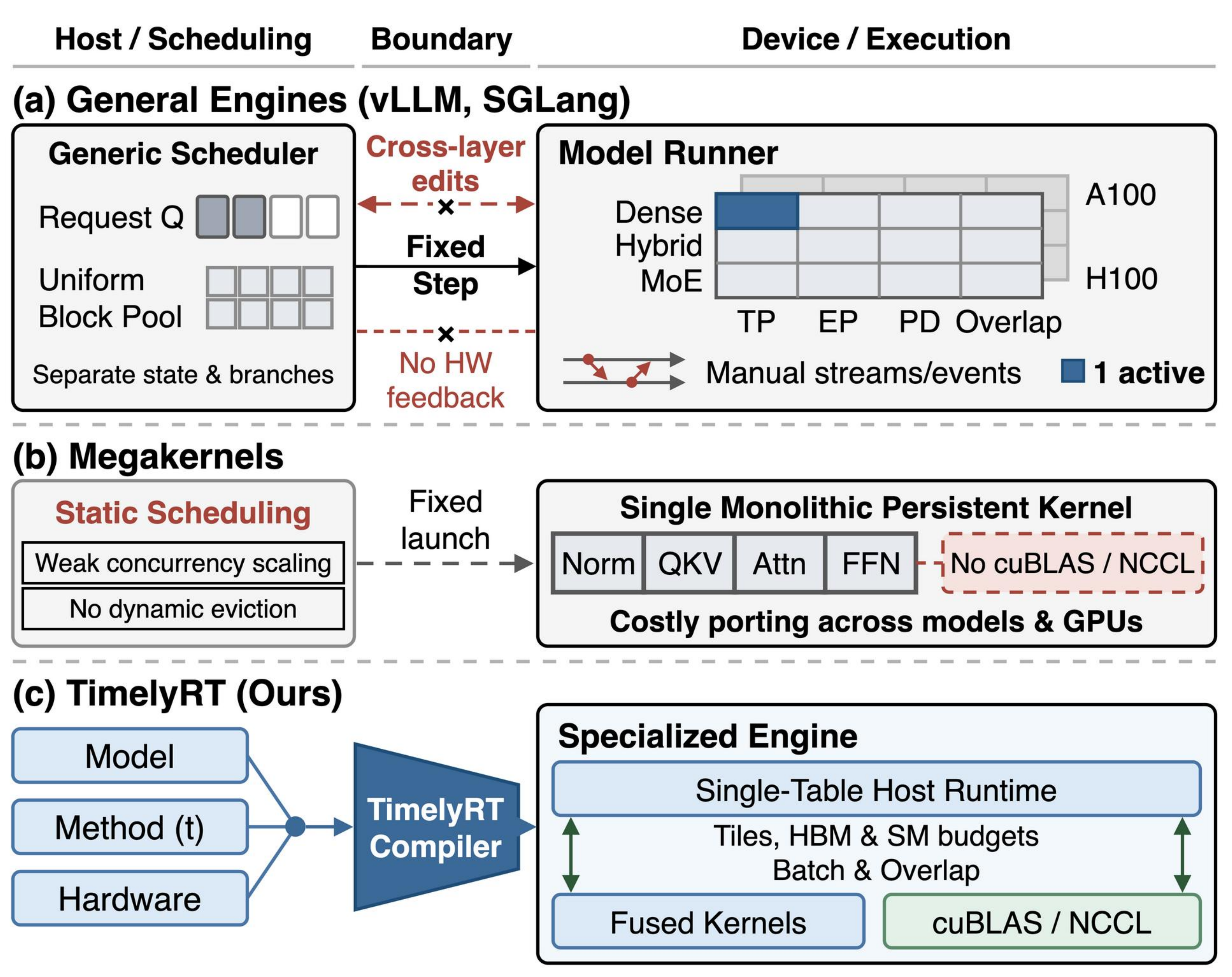}
\caption{Comparison of LLM serving architectures.
(a)~General-purpose engines split host scheduling from model execution across a fixed boundary without hardware feedback.
(b)~Megakernels remove host overhead at the cost of vendor libraries (cuBLAS, NCCL), dynamic page eviction, and portability.
(c)~\project compiles modular model, logical-time ($t$), and hardware specifications into a specialized host runtime and fused kernels that can leverage optimized vendor libraries.}
\label{fig:intro-paradigm}
\end{figure}

Existing serving runtimes hinder this specialization from two opposite extremes (\cref{fig:intro-paradigm}a--b).
General-purpose frameworks such as vLLM~\cite{vllm}, SGLang~\cite{sglang}, and TensorRT-LLM~\cite{trtllm} place a fixed step boundary and uniform block pool between a host scheduler and a model runner (\cref{fig:intro-paradigm}a).
Although each deployment uses one model, method, and GPU, supporting every combination across this interface accumulates unused branches, manual stream-event code, and cross-layer edits.
At runtime, synchronous two-layer tracking costs up to 15.8\% of H100 decode time, asynchronous scheduling still bottlenecks short steps, and transferring \KVC only after a full forward pass adds 37--56\,ms PCIe handoff stalls (\cref{sec:background}).
Splitting the host scheduler from GPU execution also hides kernel tile sizes, workspace bounds, and SM demands from scheduling decisions, causing host policies and kernels to contend on HBM and SMs and cutting throughput by up to 47\% under static overlap.
Point-solution extensions~\cite{jenga,nanoflow,bullet,pie} patch individual pools or schedules without removing this interface.
At the other extreme, persistent megakernels (\cref{fig:intro-paradigm}b) collapse multi-layer execution into one resident GPU kernel to remove host dispatch.
Handwritten megakernels~\cite{megakernel_zoo} require per-scenario rewrites, omit chunked prefill, prefix caching, and collectives, and trail \project in throughput and decode latency at 64 requests (\cref{sec:eval-e2e}).
Compiled megakernels such as MPK~\cite{mpk} automate code generation, yet give up optimized vendor libraries such as cuBLAS and flexible page preemption at high concurrency.

Existing compilers cannot remove the scheduler-runner boundary because they treat inference as an isolated, stateless step.
Graph compilers (\texttt{torch.compile}~\cite{pytorch2}, TVM Relax~\cite{tvm,relax}) and operator domain-specific languages (DSLs) such as Triton~\cite{triton} and TileLang~\cite{tilelang} compile single forward passes or individual kernels, while deployment stacks such as MLC-LLM~\cite{mlcllm} pair compiled graphs with pre-built runtimes that preserve the host-device split.
Removing these runtime stalls, however, requires pipelining execution and persistent states across layers, streams, and steps, including layer-wise \KVC streaming, multi-stream microbatch overlap, and cross-step host lookahead.
Dataflow graphs express only single-step value dependencies, and ordinary asynchronous futures signal only when an output is ready to read rather than when background transfers finish reading source pages so those pages can be freed.
Multi-stream pipelining, multi-slot staging buffers, and delayed page reclamation therefore remain in handwritten host code.
Recent agentic code-synthesis systems (VibeServe~\cite{vibeserve}, MetaInfer~\cite{metainfer}) emit raw imperative engines directly, yet without a timing representation they lack static concurrency safety and global co-optimization.

Our key insight is that compiling a serving engine end to end requires lifting per-axis state formats and explicit logical time ($t$) above individual operators into one statically checkable representation.
We present \project, a compiler framework that generates bespoke LLM serving engines from modular model, inference method, and hardware specifications (\cref{fig:intro-paradigm}c).
At the frontend, \project provides \textbf{the Timely language and static well-formedness checking} (\cref{sec:dsl}), attaching per-axis state layouts and $t$ annotations to single-request model math.
Timely enables users to directly orchestrate multi-stream overlap, early output forwarding versus safe buffer reuse, and cross-step pipelining without manually writing streams, events, or fixed hardware durations.
From these annotations, an independent small-step operational semantics statically checks timing and state-slice safety across causal readiness, disjoint writes, and deadlock freedom, allowing users and compiler search to explore overlap, lookahead, and state layouts safely before lowering.

From checked Timely specifications, \project compiles $t$ schedules, state layouts, and device operators together through a \textbf{unified three-layer \project IR} (\cref{sec:comp-ir}).
Jointly lowering host control and device operators removes the fixed scheduler-runner boundary, generating a single-table host runtime and fused kernels that compose directly with optimized vendor libraries such as cuBLAS and NCCL.
Over this representation, compiler passes perform \textbf{$t$-driven synthesis and cross-layer co-optimization} (\cref{sec:comp-coopt,sec:comp-codegen}), synthesizing streams, multi-slot lookahead buffer lifetimes, delayed \KVC page reclamation until every accessing kernel or transfer finishes, and minimal synchronization events.
Because $t$ phases specify logical order without fixing physical kernel boundaries, \project also fuses memory-bound chains across phases whenever no concurrent consumer reads an intermediate output.
Planning device regions before host lowering also feeds compiled kernel tile sizes and workspace bounds back into host planning, jointly budgeting HBM to preserve shared prefixes and aligning prefill chunks to tile waves.
Across GPUs, hardware contention rules guide SM partitioning between compute and communication streams and enable synchronization-free switching between serial and overlapped plans.

\begin{figure}[!t]
\centering
\includegraphics[width=\columnwidth]{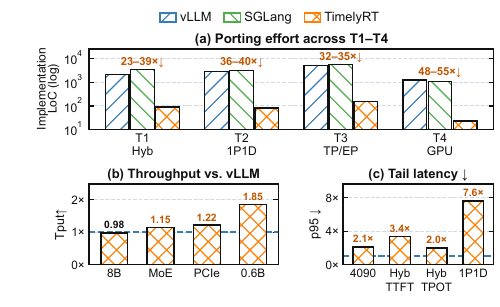}
\caption{\project results (\cref{sec:evaluation}): (a)~porting LoC across T1--T4, (b)~peak throughput vs.\ vLLM, and (c)~p95 tail-latency reductions.}
\label{fig:intro-headline}
\end{figure}

We implement \project on LLVM/MLIR and evaluate dense, MoE, and hybrid models across single- and multi-GPU deployments on RTX~4090, A100, and H100 GPUs (\cref{fig:intro-headline}, \cref{sec:implementation,sec:evaluation}).
As \cref{fig:intro-headline} shows, \project cuts cross-scenario porting effort by 23--55$\times$ (under 150 Timely LoC per deployment) while checking, searching, and compiling in seconds.
Generated engines deliver up to 1.85$\times$ higher output throughput and 7.6$\times$ lower p95 tail latency across MoE, hybrid, PCIe, and disaggregated workloads.

\section{Background and Motivation}
\label{sec:background}

\subsection{Two-Layer Customization and Stalls}
\label{sec:bg-boundaries}

\begin{figure}[!t]
\centering
\begin{subfigure}[b]{0.488\columnwidth}
  \centering
  \includegraphics[width=\linewidth]{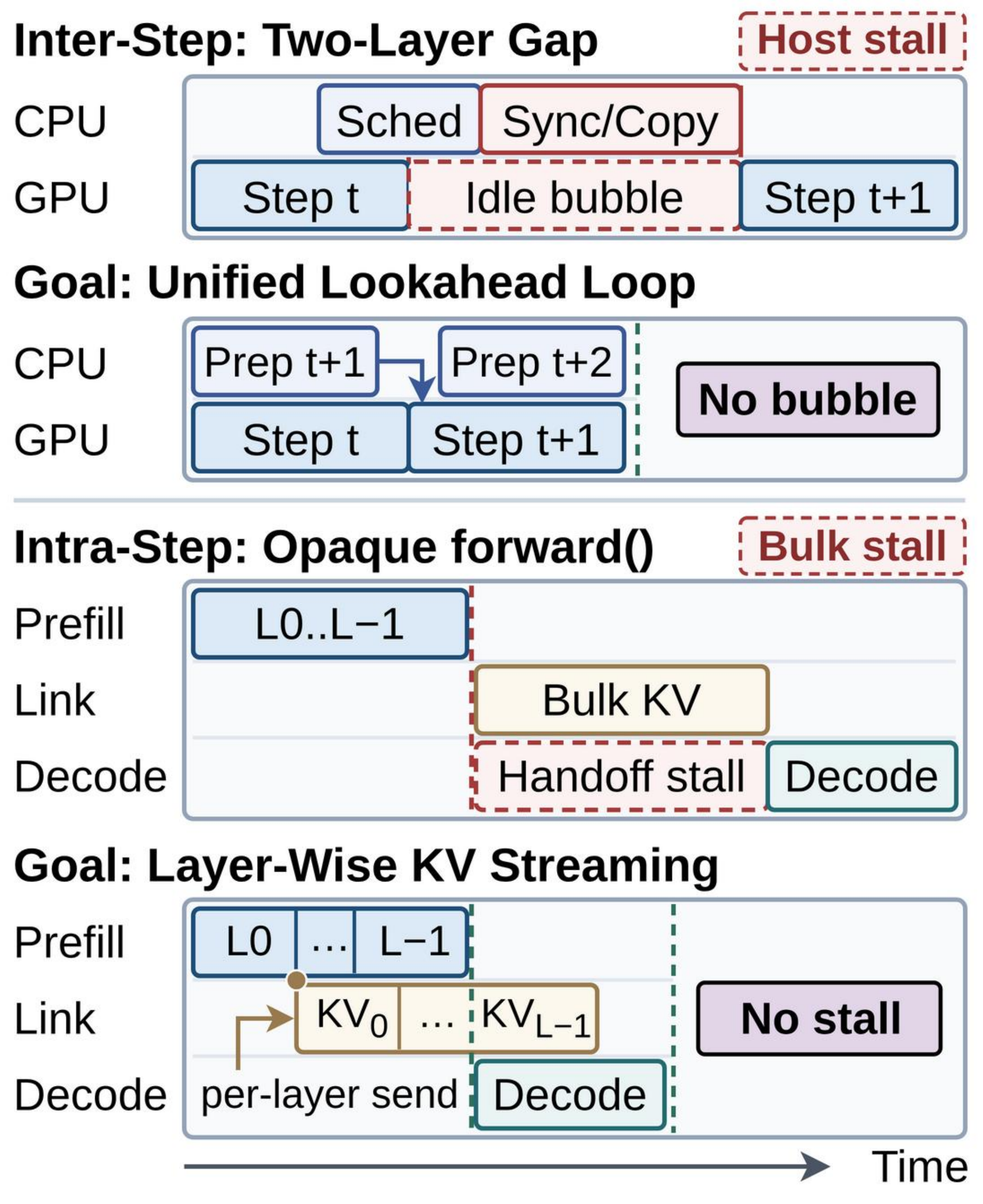}
  \subcaption{Opaque runtime boundaries.}
  \label{fig:bg-boundary-schematic}
\end{subfigure}
\hfill
\begin{subfigure}[b]{0.488\columnwidth}
  \centering
  \includegraphics{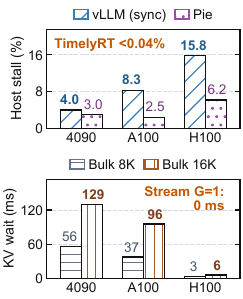}
  \subcaption{Stalls on faster GPUs.}
  \label{fig:bg-boundary-data}
\end{subfigure}
\caption{Boundary stalls across GPU generations from two-layer host synchronization (top) and bulk prefill-decode \KVC handoffs (bottom) on Qwen3-8B.}
\label{fig:bg-boundary}
\end{figure}

General-purpose serving engines~\cite{vllm,sglang,trtllm} support continuous batching~\cite{orca} across diverse models by decoupling a host scheduler and a uniform paged block pool from a GPU model runner.
Because scheduling, page allocation, metadata packing, and stream control span both sides of this interface, supporting new pipelines or state layouts requires coordinated cross-layer edits and leaves unused feature branches on the hot path.
The same uniform block pool also mismatches models with heterogeneous per-layer states, such as hybrid architectures mixing full attention with sliding-window or recurrent layers, which retains expired blocks or adds padding waste~\cite{jenga}.
Heterogeneous allocators such as Jenga~\cite{jenga} curb this memory waste at the pool level, yet remain behind the fixed scheduler-runner interface and cannot co-specialize host metadata packing or multi-stream execution.

Beyond customization effort, this boundary adds runtime overhead between iterations and across disaggregated stages (\cref{fig:bg-boundary}).
As Qwen3-8B decode kernel time drops 2.6$\times$ from RTX~4090 to H100, synchronous two-layer metadata tracking and WebAssembly boundary calls expose 4.0--15.8\% of iteration time in vLLM and 2.5--6.2\% in Pie~\cite{pie} (\cref{fig:bg-boundary}b, top).

Asynchronous scheduling in vLLM and SGLang overlaps CPU preparation with GPU execution without reducing two-layer state-update and packing work (\cref{fig:bg-boundary}a, top), which leaves residual bubbles and bottlenecks throughput when small models, fast GPUs, or stop-string checks shrink steps to a few milliseconds (\cref{sec:eval-micro}).
Hand-coding lookahead across two layers also requires manual double buffering and delayed block frees, whereas \project compiles a single-table loop with automatic lookahead to hold stalls below 0.04\% (\cref{fig:bg-boundary}b, top).

Inter-step scheduling also leaves each model pass as one opaque \texttt{forward} call.
In two-GPU prefill-decode (PD) disaggregation~\cite{distserve,mooncake}, this bulk boundary (\texttt{Bulk G=36}) delays transfer until all 36 layers finish (\cref{fig:bg-boundary}a, bottom), exposing 3--56\,ms on 8K prompts and 6--129\,ms on 16K prompts across H100, A100, and RTX~4090 (\cref{fig:bg-boundary}b, bottom).
Streaming each layer's \KVC upon completion (\texttt{Stream G=1}) overlaps transfers with trailing prefill layers and reduces exposed handoff wait to 0\,ms across all three platforms.

\subsection{Cross-Layer Hardware Contention}
\label{sec:bg-hardware-conflict}

\begin{figure}[!t]
\centering
\begin{subfigure}[b]{0.488\columnwidth}
  \centering
  \includegraphics[width=\linewidth]{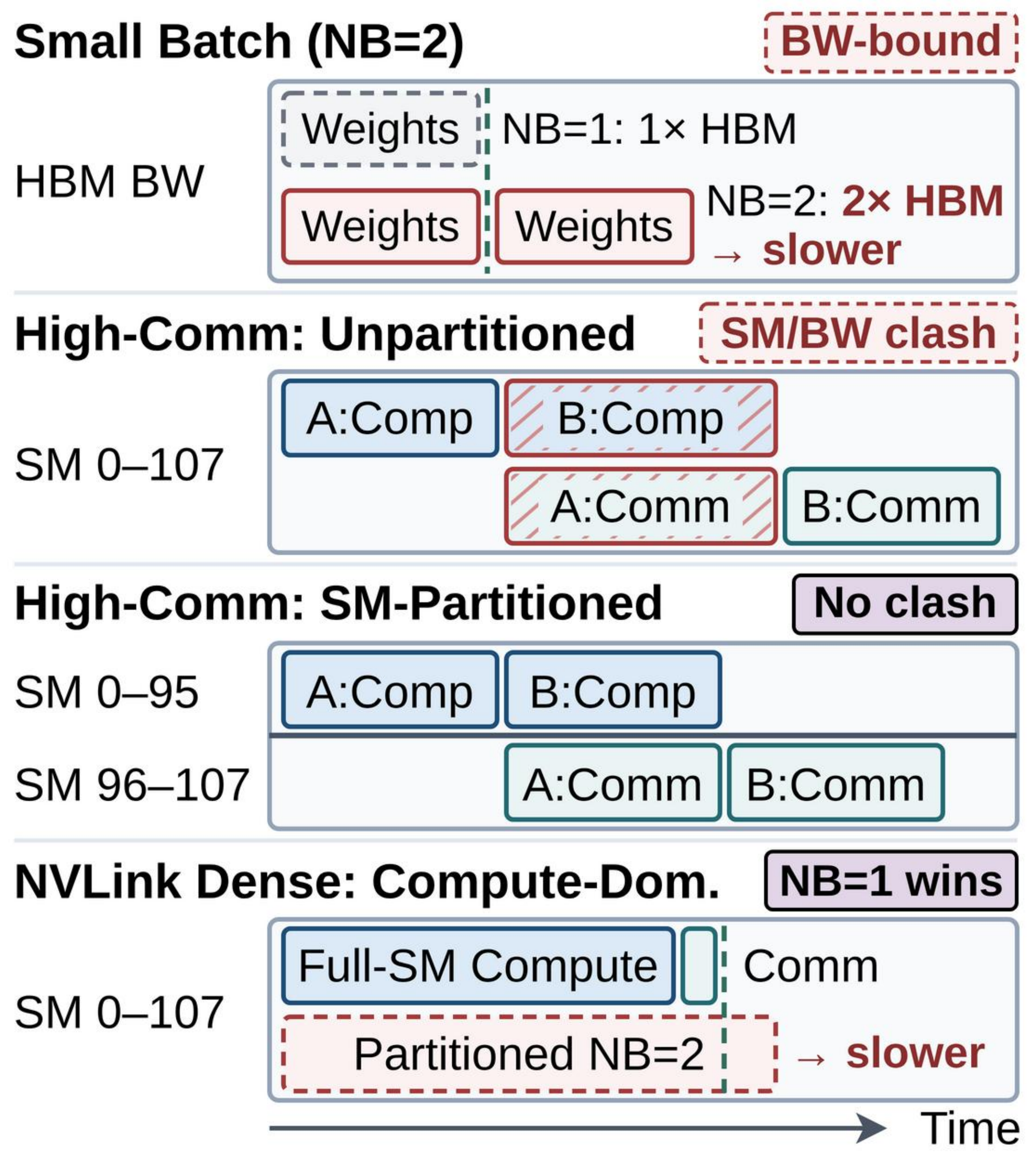}
  \subcaption{Overlap regimes.}
  \label{fig:bg-overlap-schematic}
\end{subfigure}
\hfill
\begin{subfigure}[b]{0.488\columnwidth}
  \centering
  \includegraphics{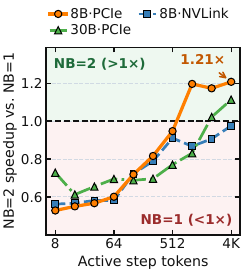}
  \subcaption{Batch \& link crossover.}
  \label{fig:bg-overlap-data}
\end{subfigure}
\caption{Compute-communication overlap trade-offs across batch sizes, models, and interconnects (illustrated on a 108-SM A100).}
\label{fig:bg-overlap}
\end{figure}

In multi-GPU serving, compute kernels and collectives share SMs and HBM bandwidth, so the best overlap plan shifts across batch sizes, models, and links (\cref{fig:bg-overlap}).
Splitting a step into two microbatches (\texttt{NB=2} versus serial \texttt{NB=1}) overlaps one microbatch's collectives with another's compute, yet no static choice wins everywhere (\cref{fig:bg-overlap}b).
On small decode batches ($\le$64 tokens), \texttt{NB=2} reads weights twice (\cref{fig:bg-overlap}a, top) and slows execution to 0.53--0.73$\times$ of \texttt{NB=1}.
On large PCIe batches ($\ge$1,024 tokens on $2\times\text{A100}$ PXB), \texttt{NB=2} reaches 1.21$\times$ speedup on Qwen3-8B and 1.11$\times$ on Qwen3-30B-A3B, whereas on fast NVLink ($2\times\text{A100}$ NV12) reserving communication SMs slows GEMMs more than overlap saves and holds \texttt{NB=2} at or below 0.98$\times$ (\cref{fig:bg-overlap}a, middle and bottom).
Point-solution schedulers~\cite{nanoflow,bullet} apply microbatching or SM partitioning outside model compilation, whereas avoiding both contention and small-batch regressions requires hardware-guided plan selection with synchronization-free \texttt{NB=1}/\texttt{NB=2} switching.

\begin{figure}[!t]
\centering
\includegraphics[width=\columnwidth]{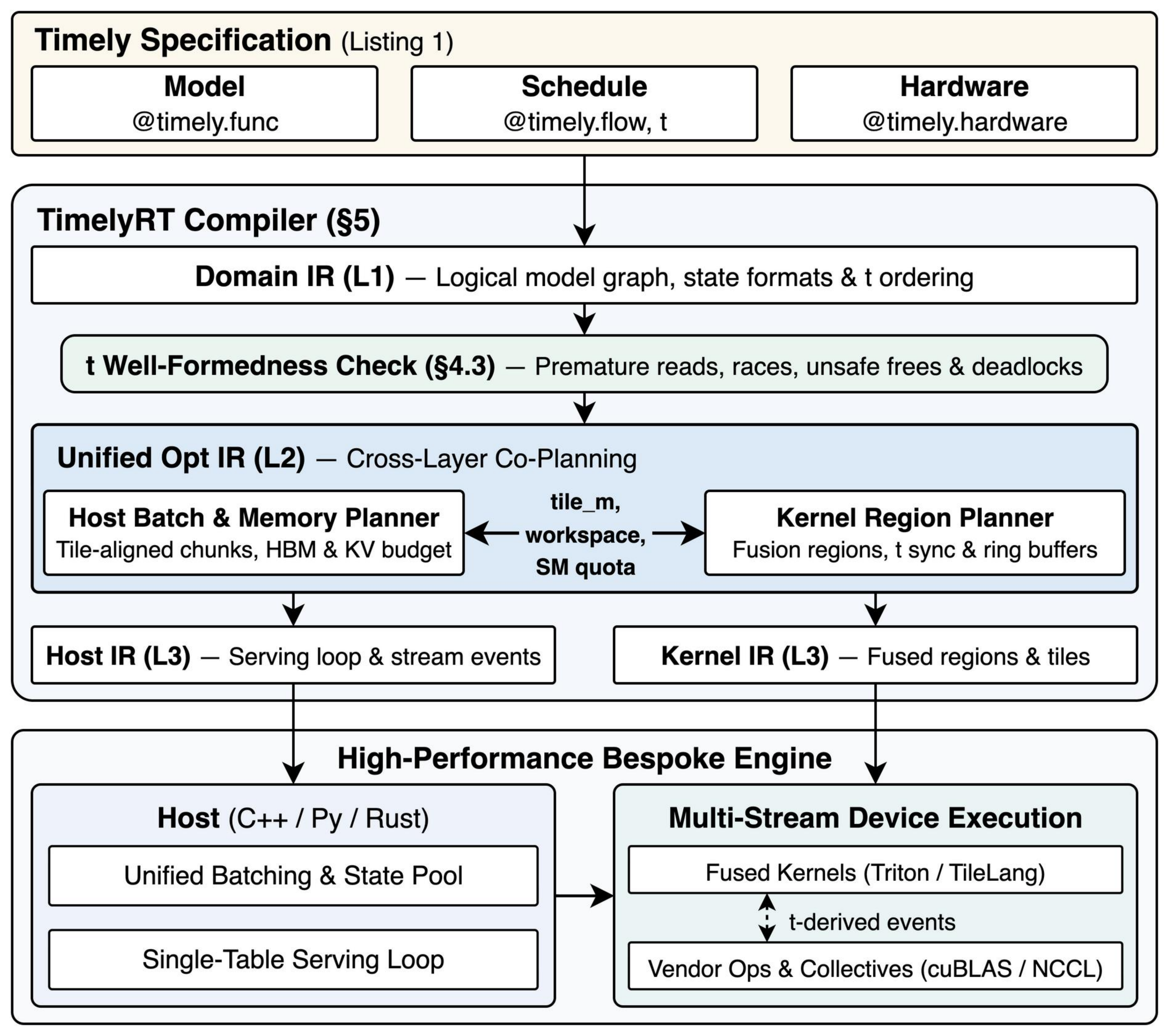}
\caption{End-to-end architecture of \project.}
\label{fig:overview}
\end{figure}

Within a single GPU, the fixed boundary also hides operator workspace bounds and kernel tile dimensions from host scheduling.
Independently sized workspaces and private CUDA Graph~\cite{cudagraph} pools shrink HBM available for the \KVC pool and trigger avoidable prefix evictions, while chunked prefill~\cite{sarathi} sized without kernel tile dimensions leaves trailing thread-block waves partly empty.
Eliminating these single-GPU conflicts requires feeding compiled tile sizes and workspace bounds back into host batching and joint HBM budgeting.

\subsection{Limits of Stateless Compilers}
\label{sec:bg-dependencies}

Existing graph compilers (\texttt{torch.compile}~\cite{pytorch2}, TVM Relax~\cite{tvm,relax}) and operator DSLs (Triton~\cite{triton}, TileLang~\cite{tilelang}) cannot replace handwritten serving runtimes because they compile only isolated, stateless forward steps or single kernels as producer-consumer dataflow graphs.
First, dataflow edges express only value dependencies and cannot specify whether independent branches launch serially, concurrently, or at staggered offsets (\cref{fig:bg-overlap}a).
Second, they do not separate when newly written state becomes valid to read or send from when background transfers finish reading source pages so those pages can be reclaimed (\cref{fig:bg-boundary}a, bottom).
Third, stateless graphs cannot track persistent multi-request states or multi-slot page-locked (\emph{pinned}) direct memory access (DMA) buffers across continuous-batching iterations (\cref{fig:bg-boundary}a, top).

Because these timing and lifetime relations stay outside the compiler, developers must hand-code overlap, multi-buffering, and delayed page reclamation with low-level stream events, which risks concurrency races and blocks automated schedule search.
Agentic code-synthesis systems (VibeServe~\cite{vibeserve}, MetaInfer~\cite{metainfer}) emit low-level host and kernel code directly, yet still lack formal timing semantics and a unified IR for static safety checks or cross-layer resource planning.
Compiling bespoke serving engines end to end therefore requires a frontend language with per-axis state declarations and statically checkable logical-time annotations, paired with a multi-level compiler that lowers host control and GPU kernels together under explicit hardware contention rules.

\section{Overview}
\label{sec:overview}

\begin{lstlisting}[style=taustyle, float=!t, caption={A Timely module combining model (Lines~1--7), inference method (Lines~8--15), and hardware (Lines~16--21) specifications.}, label={lst:tau-spec}]
K = timely.State((L,R,S,Hk,Dh),
          (dense,singleton,paged(16),dense,dense))
@timely.func                   # Model: single-request math
def layer(h: Tile["N,D"], w, K, V, *, l, r, pos):
  q, k, v = proj_rope(rms_norm(h, w.norm), w, pos)
  timely.store(K[l,r,pos:pos+N], k); ...
  return ffn(h, timely.attn(q, timely.load(K[l,r,:pos+N]), ...))
@timely.flow(chunk_align="tile_m", eviction="lifo") # Method
def serve(req, state):
  toks = timely.req_prompt(req)
  for t in range(req.max_tok):
    y = timely.submit(model, toks, state, chunk=True).at(t)
    toks = timely.sample(y, wait=False)     # async on GPU
    timely.emit(req, toks).at(timeof(toks)) # send when ready
  # auto-free after reads
@timely.hardware               # Hardware
def gpu():
  sm = timely.ResourcePool("sm")
  bw = timely.ResourcePool("hbm_bw")
  timely.ContentionRule(sm, ("compute","comm"), "partition")
  timely.ContentionRule(bw, ("compute","comm"), "shared")
\end{lstlisting}

\subsection{Timely Specifications and Scope}
\label{sec:ov-inputs}

A Timely module combines three parts (\cref{fig:overview}, top; \cref{lst:tau-spec}).
The \emph{model} (Lines~1--7) writes single-request math (\texttt{@timely.func}) and per-axis state layouts (\texttt{timely.State}), where \texttt{K} gives each active request one stable slot along \texttt{R} (\texttt{singleton}).
The \emph{inference method} (Lines~8--15) defines request progression in \texttt{@timely.flow}, paired with \texttt{@timely.schedule} for cross-stream timing (\cref{sec:tau-time}).
Inside \texttt{serve}, \texttt{.at(t)} orders step submissions in logical time without blocking the host so asynchronous GPU steps can pipeline across iterations, and \texttt{timely.emit} uses \texttt{timeof(toks)} to emit ready tokens as soon as sampling finishes.
When \texttt{serve} ends (Line~15), users write no manual release call because the compiler tracks read lifetimes and frees the request's state pages automatically once all reads finish.
The \emph{hardware specification} (Lines~16--21) declares GPU resource pools and whether concurrent compute and communication streams partition or share them.

\project focuses compilation on the layer that governs serving performance: host scheduling, state layouts, cross-operator fusion, and multi-stream execution.
Above the engine, HTTP handling, tokenization, and text decoding connect through request and token queues outside compilation.
Below the engine, \project delegates kernel code generation to existing kernel compilers (such as Triton or TileLang) and calls vendor libraries (such as cuBLAS and NCCL) for matrix math and collectives.
This boundary avoids rewriting matrix primitives as megakernels do while keeping full control over host-device coordination.

\subsection{Compilation Pipeline}
\label{sec:ov-pipeline}

\project lowers a Timely module through three unified \project IR layers (\cref{fig:overview}, middle; \cref{sec:comp-ir}).
First, the frontend parses the module into Domain IR (L1), preserving single-request math, state layouts, request flows, and $t$ annotations.
The compiler then checks L1 well-formedness against Timely's operational semantics (\cref{sec:tau-semantics}) to rule out premature reads, write races, unsafe page frees, and deadlocks.
Next, well-formed L1 lowers into Unified Optimization IR (L2), which expands single-request code into one batched host-device graph.
Using kernel tile and workspace queries alongside $t$ ordering and hardware rules, L2 co-plans host chunking, HBM budgets, stream synchronization, operator fusion, and multi-GPU overlap (\cref{sec:comp-coopt,sec:comp-codegen}).

Finally, L2 splits into target-independent L3 Host IR and Kernel IR, checks for zero dynamic allocation in the serving loop, and emits the standalone engine.
Target emitters generate a single-table host runtime (in C++, Python, or Rust) that coordinates fused Triton or TileLang kernels and vendor libraries via $t$-derived events (\cref{sec:implementation}).
Compiling host control, state layouts, and GPU kernels through one checked IR removes the boundary stalls and resource blind spots in \cref{sec:background}.

\section{The Timely Language}
\label{sec:dsl}

\subsection{Why Timely}
\label{sec:tau-why}

As \cref{sec:bg-dependencies} shows, stateless dataflow graphs cannot express cross-branch overlap, early value readiness versus full memory-access completion, or cross-step buffer lifetimes.
Ordinary asynchronous futures or event handles track only when a value becomes ready, so they cannot separate early output readiness from safe memory reuse or express relative launch offsets across independent branches for well-formedness checking and search.
Without language support for these relations, developers must mix manual stream events and ring buffers into model code, hiding timing intent from the compiler.
Timely instead attaches explicit logical-time ($t$) annotations onto sequential model code without manual synchronization.
With $t$, developers directly orchestrate multi-stream overlap, early output forwarding versus safe buffer reuse, and cross-step pipelining, from which the compiler statically checks timing safety and synthesizes streams, buffer lifetimes, and synchronization events.
Unlike cycle-level kernel languages such as TauLang~\cite{taulang} that schedule instructions inside one operator, Timely specifies logical issue phases across asynchronous operator launches, state transfers, and request flows.

\subsection{Logical-Time Schedules}
\label{sec:tau-time}

Timely expresses concurrency and resource lifetimes across \texttt{@timely.flow}, \texttt{@timely.schedule}, and \texttt{@timely.func} through explicit \emph{logical time} ($t$) annotations rather than manual streams or events (\cref{lst:tau-spec,lst:tau-schedule}).
Every program starts from its data-dependency graph, where unannotated operations launch at the earliest phase their inputs are ready.
Developers add $t$ annotations where scheduling choices arise.
Specifically, \texttt{op(...).at(t)} sets an operation's issue phase without inserting a completion barrier.
When \texttt{op1} and \texttt{op2} have no data dependency, \texttt{op1().at(1)} and \texttt{op2().at(2)} allow \texttt{op2} to launch at phase~2 while \texttt{op1} is still running.
For repeated branches, \texttt{timely.domain(NB, at=lambda b: timely.T + b * II)} staggers \texttt{NB} microbatches from the schedule's local logical-time origin \texttt{timely.T} by an \emph{initiation interval} \texttt{II}~\cite{modulo_scheduling}.
To separate value readiness from memory reuse, \texttt{timeof(x)} gives the phase when output or state slice \texttt{x} becomes valid to read, whereas \texttt{end(d)} gives the phase when call or transfer \texttt{d} finishes all internal writes and background transfers so source memory can be reused.
For a primitive operation \texttt{timeof} and \texttt{end} coincide, whereas a composite call such as \texttt{prefill} publishes each layer's \KVC slice early at \texttt{timeof(K\_pre[l])} while trailing layers continue until \texttt{end}.

\begin{lstlisting}[style=taustyle, float=!t, caption={Logical-time schedules in Timely: TP microbatch overlap (Lines~1--6) and layer-wise PD streaming (Lines~7--14).}, label={lst:tau-schedule}]
@timely.schedule                       # TP microbatch overlap
def tp_overlap(X, w, K, V, *, NB, II):
  D = timely.domain(NB, at=lambda b: timely.T + b * II)
  for b in D:
    a = timely.all_reduce(attn(timely.load(X[b]).at(D[b]), ...))
    timely.store(X[b], timely.all_reduce(ffn(a, w), group="tp"))
@timely.schedule                       # Layer-wise PD streaming
def pd_stream(ids, K_pre, K_dec, w):
  logits = prefill(ids, K_pre, w)
  for l in range(L):
    c[l] = timely.copy(K_dec[l], K_pre[l]).at(timeof(K_pre[l]))
  h = embed(timely.sample(logits).at(timeof(logits)), w)
  for l in range(L):
    h = dec(h, K_dec[l], w).at(max(timeof(h), end(c[l])))
\end{lstlisting}

\Cref{lst:tau-schedule} shows how concise $t$ annotations let the compiler derive multi-stream execution without hand-coded synchronization.
In tensor-parallel (TP) microbatch overlap (Lines~1--6), only \texttt{timely.load(X[b])} carries \texttt{.at(D[b])}, while \texttt{attn}, \texttt{all\_reduce}, \texttt{ffn}, and \texttt{store} remain unannotated and trigger as soon as their inputs are ready.
The stagger \texttt{II} sets the relative launch offset between microbatches without assuming fixed hardware durations.
During planning, the compiler combines \texttt{II}, \texttt{@timely.hardware} rules, and its cost model to choose stream placement, SM partitioning, or single-batch (\texttt{NB=1}) execution on small batches (\cref{sec:comp-codegen}).
Similarly, \texttt{pd\_stream} (Lines~7--14) declares no streams, events, or manual page frees, stating only that layer copies launch at \texttt{timeof(K\_pre[l])}, sampling starts at \texttt{timeof(logits)}, and decode waits for \texttt{max(timeof(h), end(c[l]))}.
From these annotations, the compiler maps \KVC copies onto a transfer stream, inserts per-layer arrival events for decode, and automatically reclaims \texttt{K\_pre[l]} pages once \texttt{c[l]} reaches \texttt{end(c[l])}.

More generally, treating $t$ as relative ordering annotations enables four classes of compiler optimization.
First, phases add no wall-clock waits and do not fix kernel boundaries, so the compiler fuses memory-bound stages across phases whenever no concurrent consumer observes an intermediate \texttt{timeof} value.
Second, same-phase operations expose concurrency and shared inputs, so the compiler can merge parallel projections into one wider matrix multiplication or split streams.
Third, parameterized offsets in MoE \texttt{all\_to\_all} pipelines, multi-stage flows, and cross-step lookahead (\cref{lst:tau-spec}) become compile-time knobs tuned automatically by the hardware cost model.
Fourth, spans from each write or launch to \texttt{end(d)} give exact lifetimes across streams and steps, so the compiler automatically sizes multi-slot DMA buffers, packs temporary memory, and inserts minimal stream events (\cref{sec:compiler}).

\subsection{Formal Semantics and Well-Formedness}
\label{sec:tau-semantics}

To check Timely schedule well-formedness and guide compiler transformations, \project defines a core calculus and small-step operational semantics over discrete logical phases $n, k \in \mathbb{N}$:
{\small
\[
\begin{aligned}
\textbf{Logical Time}\quad t &::= n \mid \operatorname{timeof}(x) \mid \operatorname{end}(d) \mid t + n \mid \max(t_1, t_2) \\
\textbf{Core Program}\quad p &::= \mathsf{skip} \mid \mathbf{let}\ (\overline{y}, d) = \mathsf{op}(\overline{x}) @ t\ \mathbf{in}\ p
\end{aligned}
\]
}
Each primitive $\mathsf{op}$ takes inputs $\overline{x}$ and binds outputs $\overline{y}$ alongside a completion handle $d$ (omitting $\overline{y}$ when empty, with unannotated $\mathsf{op}(\overline{x})$ desugaring to $\mathsf{op}(\overline{x}) @ \max_{x \in \overline{x}} \operatorname{timeof}(x)$).
A $\mathbf{let}$ term issues $\mathsf{op}(\overline{x})$ at phase $t$ and continues immediately with $p$ without waiting for $\mathsf{op}$ to finish.
In \cref{lst:tau-schedule} (Lines~11--14), one layer of \texttt{pd\_stream} after \texttt{prefill} produces KV slice $k_p$ and logits $g$ translates into three statements:
{\footnotesize
\[
\begin{aligned}
p_{\text{pd}} &\doteq \mathbf{let}\ (k_d, c) = \mathsf{copy}(k_p) @ \operatorname{timeof}(k_p)\ \mathbf{in} \\
              &\phantom{\doteq\ } \mathbf{let}\ (h, d_s) = \mathsf{sample}(g) @ \operatorname{timeof}(g)\ \mathbf{in}\ p_{\text{dec}} \\
p_{\text{dec}} &\doteq \mathbf{let}\ (y, d_y) = \mathsf{dec}(h, k_d) @ \max(\operatorname{timeof}(h), \operatorname{end}(c))\ \mathbf{in}\ \mathsf{skip}
\end{aligned}
\]
}

A runtime configuration $\langle k, \sigma, T \rangle$ tracks the current phase $k$, an environment $\sigma$ recording published values $\sigma(x) = (v, n)$ and completed handles $\sigma(d) = n$, and a multiset $T$ of active threads (pending programs $p$ and in-flight calls $\mathbf{run}(\overline{y}, d, \mathsf{op}(\overline{v}))$, dropping $\mathsf{skip}$).
Independent branches, such as microbatches of \texttt{timely.domain} in \cref{lst:tau-schedule}, enter the initial configuration $T$ as separate source threads.
Time evaluation $\llbracket t \rrbracket_\sigma \in \mathbb{N}$ resolves $\operatorname{timeof}(x)$ and $\operatorname{end}(d)$ to $n$ once $x$ or $d$ enters $\sigma$ and remains undefined beforehand:
{\footnotesize
\[
\begin{gathered}
\frac{
  \llbracket t \rrbracket_\sigma = k \qquad \forall i.\ \sigma(x_i) = (v_i, n_i) \land n_i \le k
}{
  \begin{gathered}
  \langle k, \sigma, (\mathbf{let}\ (\overline{y}, d) = \mathsf{op}(\overline{x}) @ t\ \mathbf{in}\ p) \uplus T \rangle \\
  \longrightarrow \langle k, \sigma, \mathbf{run}(\overline{y}, d, \mathsf{op}(\overline{v})) \uplus p \uplus T \rangle
  \end{gathered}
}\;\textsc{St-Start} \\[4pt]
\frac{
  \mathsf{op}(\overline{v}) \Downarrow \overline{w}
}{
  \langle k, \sigma, \mathbf{run}(\overline{y}, d, \mathsf{op}(\overline{v})) \uplus T \rangle
  \longrightarrow \langle k, \sigma[\overline{y} \mapsto (\overline{w}, k),\, d \mapsto k], T \rangle
}\;\textsc{St-Finish} \\[4pt]
\frac{
  T \ne \varnothing \qquad \text{no thread in } T \text{ can apply \textsc{St-Start} at } k
}{
  \langle k, \sigma, T \rangle \longrightarrow \langle k + 1, \sigma, T \rangle
}\;\textsc{St-Tick}
\end{gathered}
\]
}
\textsc{St-Start} enforces exact issue phase $k$, \textsc{St-Finish} fires at any phase $k$ after launch to model variable hardware duration, and \textsc{St-Tick} advances $k$ without waiting for running calls.
Composite calls need no extra core syntax because they expand into internal primitive calls whose early stage publishes $y$ at $k_1$ before trailing work finishes $d$ at $k_2 \ge k_1$, giving $\operatorname{timeof}(y) \le \operatorname{end}(d)$.
These rules define legality conditions for \project's compiler passes (\cref{sec:compiler}).
Fusing stages across phases preserves observable updates in $\sigma$ whenever no concurrent branch reads an intermediate $\operatorname{timeof}(y)$.
Independent $\mathbf{run}$ calls map to separate streams with events only on cross-stream $\operatorname{timeof}$ or $\operatorname{end}$ dependencies, while launch-to-$\operatorname{end}(d)$ intervals bound safe buffer reuse and automatic page reclamation.

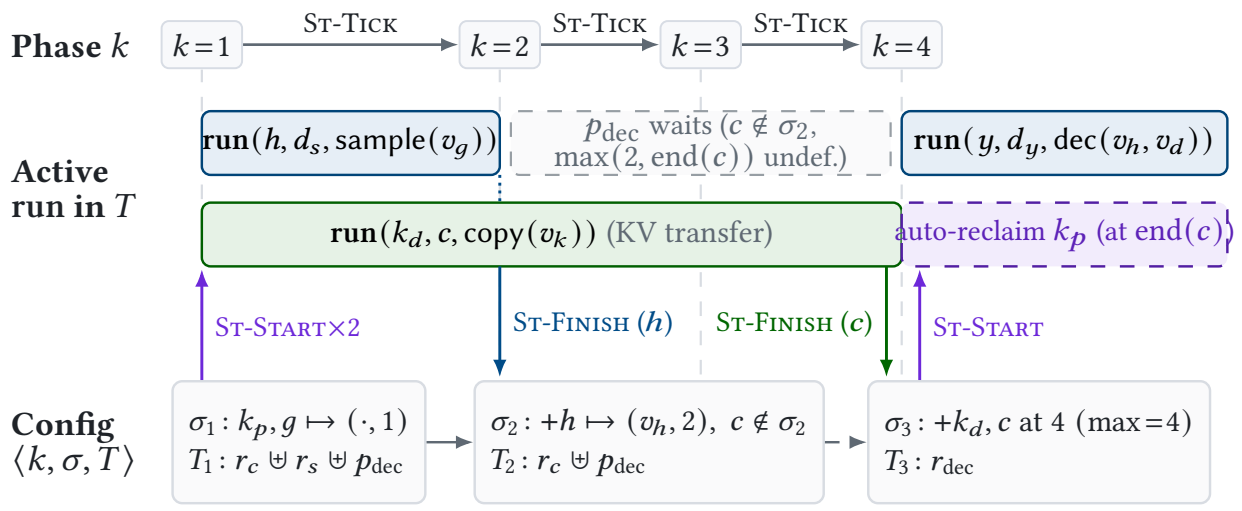
\begin{figure}[!t]
\centering
\resizebox{\columnwidth}{!}{
\begin{tikzpicture}[
  x=1cm, y=1cm,
  >={Latex[length=3.6pt, width=2.8pt]},
  font=\sffamily\scriptsize,
  phasebadge/.style={
    draw=tauborder, fill=taubg, rounded corners=1.5pt,
    inner xsep=2.2pt, inner ysep=1.6pt, minimum height=0.34cm,
    font=\fontsize{6.6}{7.6}\selectfont\color{vsctext}
  },
  compbar/.style={
    draw=taukw!75!black, fill=taukw!10, rounded corners=1.8pt,
    line width=0.5pt
  },
  copybar/.style={
    draw=vsccmt!75!black, fill=vsccmt!10, rounded corners=1.8pt,
    line width=0.5pt
  },
  relbar/.style={
    draw=vsctime!75!black, fill=vsctime!9, rounded corners=1.8pt,
    line width=0.5pt
  },
  waitbox/.style={
    draw=taucmt!65, fill=vscbg, dashed, rounded corners=1.8pt,
    line width=0.45pt
  },
  statebox/.style={
    draw=vscborder, fill=vscbg, rounded corners=2pt,
    line width=0.5pt, inner xsep=3.2pt, inner ysep=2.6pt, align=left,
    font=\fontsize{6.3}{7.9}\selectfont\color{vsctext}
  },
  rulelbl/.style={
    font=\rmfamily\fontsize{5.9}{6.8}\selectfont\scshape,
    inner sep=1pt
  }
]

\foreach \x in {1.50, 3.65, 5.10, 6.55} {
  \draw[vscborder, dashed, line width=0.45pt] (\x, 1.00) -- (\x, 3.20);
}

\node[anchor=west, align=left, font=\rmfamily\fontsize{7.0}{8.2}\selectfont\bfseries\color{vsctext}] at (0.0, 3.38) {Phase $k$};
\node[anchor=west, align=left, font=\rmfamily\fontsize{7.0}{8.2}\selectfont\bfseries\color{vsctext}] at (0.0, 2.34) {Active\\[-1pt]$\mathbf{run}$ in $T$};
\node[anchor=west, align=left, font=\rmfamily\fontsize{7.0}{8.2}\selectfont\bfseries\color{vsctext}] at (0.0, 0.50) {Config\\[-1pt]$\langle k, \sigma, T \rangle$};

\node[phasebadge] (p1) at (1.50, 3.38) {$k\!=\!1$};
\node[phasebadge] (p2) at (3.65, 3.38) {$k\!=\!2$};
\node[phasebadge] (p3) at (5.10, 3.38) {$k\!=\!3$};
\node[phasebadge] (p4) at (6.55, 3.38) {$k\!=\!4$};

\draw[->, line width=0.55pt, color=taucmt] (p1) -- node[above=1.2pt, rulelbl, color=vsctext] {St-Tick} (p2);
\draw[->, line width=0.55pt, color=taucmt] (p2) -- node[above=1.2pt, rulelbl, color=vsctext] {St-Tick} (p3);
\draw[->, line width=0.55pt, color=taucmt] (p3) -- node[above=1.2pt, rulelbl, color=vsctext] {St-Tick} (p4);

\draw[densely dotted, line width=0.6pt, color=taukw!85!black] (3.65, 2.44) -- (3.65, 1.78);

\draw[compbar] (1.50, 2.44) rectangle (3.65, 2.90);
\node[font=\fontsize{6.4}{7.4}\selectfont] at (2.575, 2.67) {$\mathbf{run}(h, d_s, \mathsf{sample}(v_g))$};

\draw[waitbox] (3.73, 2.44) rectangle (6.47, 2.90);
\node[align=center, font=\fontsize{6.0}{6.9}\selectfont\color{taucmt}] at (5.10, 2.67) {$p_{\text{dec}}$ waits ($c \notin \sigma_2$,\\[-0.5pt]$\max(2, \operatorname{end}(c))$ undef.)};

\draw[compbar] (6.55, 2.44) rectangle (8.90, 2.90);
\node[font=\fontsize{6.4}{7.4}\selectfont] at (7.725, 2.67) {$\mathbf{run}(y, d_y, \mathsf{dec}(v_h, v_d))$};

\draw[copybar] (1.50, 1.78) rectangle (6.55, 2.24);
\node[font=\fontsize{6.4}{7.4}\selectfont] at (4.025, 2.01) {$\mathbf{run}(k_d, c, \mathsf{copy}(v_k))$ \textcolor{taucmt}{\textrm{(KV transfer)}}};

\draw[relbar, dashed] (6.55, 1.78) rectangle (8.90, 2.24);
\node[font=\fontsize{6.0}{7.0}\selectfont\color{vsctime!85!black}] at (7.725, 2.01) {auto-reclaim $k_p$ (at $\operatorname{end}(c)$)};

\node[statebox, anchor=north west, minimum height=0.88cm] (s1) at (1.28, 0.96) {
  $\sigma_1\!: k_p,g \mapsto (\cdot, 1)$\\
  $T_1\!: r_c \uplus r_s \uplus p_{\text{dec}}$
};

\node[statebox, anchor=north west, minimum height=0.88cm] (s2) at (3.46, 0.96) {
  $\sigma_2\!: +h \mapsto (v_h, 2),\; c \notin \sigma_2$\\
  $T_2\!: r_c \uplus p_{\text{dec}}$
};

\node[statebox, anchor=north west, minimum height=0.88cm] (s4) at (6.30, 0.96) {
  $\sigma_3\!: +k_d,c \text{ at } 4\; (\max\!=\!4)$\\
  $T_3\!: r_{\text{dec}}$
};

\draw[->, line width=0.5pt, color=taucmt] (s1.east) -- (s2.west);
\draw[->, dashed, line width=0.5pt, color=taucmt] (s2.east) -- (s4.west);

\draw[->, line width=0.6pt, color=vsctime] (1.50, 0.96) -- (1.50, 1.76)
  node[pos=0.48, right=1.5pt, rulelbl, color=vsctime] {St-Start$\times 2$};

\draw[->, line width=0.6pt, color=taukw!85!black] (3.65, 1.78) -- (3.65, 0.98)
  node[pos=0.52, right=1.5pt, rulelbl, color=taukw!85!black] {St-Finish ($h$)};

\draw[->, line width=0.6pt, color=vsccmt!80!black] (6.44, 1.78) -- (6.44, 0.98)
  node[pos=0.52, left=1.5pt, rulelbl, color=vsccmt!80!black] {St-Finish ($c$)};
\draw[->, line width=0.6pt, color=vsctime] (6.68, 0.96) -- (6.68, 1.76)
  node[pos=0.48, right=1.5pt, rulelbl, color=vsctime] {St-Start};

\end{tikzpicture}
}
\vspace{-4pt}
\caption{Operational execution of single-layer \texttt{pd\_stream} ($p_{\text{pd}}$, \cref{lst:tau-schedule}) across phases $k = 1 \dots 4$ ($r_c, r_s, r_{\text{dec}}$ denote the active $\mathbf{run}$ threads shown above).}
\label{fig:tau-trace}
\end{figure}

\noindent\textbf{Example.}
\Cref{fig:tau-trace} traces $p_{\text{pd}}$ from $\sigma_1 = \{k_p \mapsto (v_k, 1),\, g \mapsto (v_g, 1)\}$.
At $k = 1$, both $\mathsf{copy}$ and $\mathsf{sample}$ satisfy $\llbracket t \rrbracket_{\sigma_1} = 1$ and issue via \textsc{St-Start}, overlapping \KVC transfer with sampling in $T_1$.
When $\mathsf{sample}$ finishes at $k = 2$, \textsc{St-Finish} records $h \mapsto (v_h, 2)$ in $\sigma_2$, yet $c \notin \sigma_2$ keeps $\operatorname{end}(c)$ undefined and holds $p_{\text{dec}}$ while \textsc{St-Tick} advances $k$ past~$2$ and~$3$.
Once $\mathsf{copy}$ completes at $k = 4$ and records $k_d \mapsto (v_d, 4)$ and $c \mapsto 4$ in $\sigma_3$, \textsc{St-Tick} pauses at $k = 4$ until $\mathsf{dec}(h, k_d)$ launches at $\max(2, 4) = 4$.
Because $c$ is the last reader of $k_p$, the compiler also knows statically that $k_p$'s physical pages can be safely reclaimed at $\operatorname{end}(c) = 4$ without manual release code.

\noindent\textbf{Well-Formedness Check.}
Because $t$ gives developers direct control over issue ordering, multi-stream concurrency, and buffer reuse, ill-formed annotations can violate an operation's dataflow or memory-access semantics and cause schedule deadlocks or memory races.
Before lowering L1 to L2, the compiler rejects four classes of errors statically:
\begin{itemize}[leftmargin=*,nosep,topsep=3pt]
\item \emph{Uncovered dependencies:} binding an operation that reads a variable-duration input to a constant phase (such as $\mathsf{dec}(h, k_d) @ 3$ in $p_{\text{pd}}$) misses its launch phase if the predecessor finishes late, so $t$ must statically cover every input's ready time.
\item \emph{Premature buffer reuse:} overwriting or reusing a shared buffer or request slot at one branch's \texttt{timeof} while another stream still reads it corrupts in-flight transfers, so in-place reuse must follow \texttt{end} of all prior readers.
\item \emph{Phase inversion:} writing $t_2 < t_1$ across nested sequential $\mathbf{let}$ bindings causes the later statement to miss its target phase, so sequential statements within one thread must satisfy $t_1 \le t_2$.
\item \emph{State-slice conflicts:} concurrent or pipelined accesses to persistent state slices can read uninitialized ranges or overlap writes, so the compiler solves linear slice-index constraints alongside $t$ ordering to ensure initialized reads and disjoint concurrent writes.
\end{itemize}

\section{The \project Inference Engine Compiler}
\label{sec:compiler}

\begin{figure}[!t]
\centering
\includegraphics[width=\columnwidth]{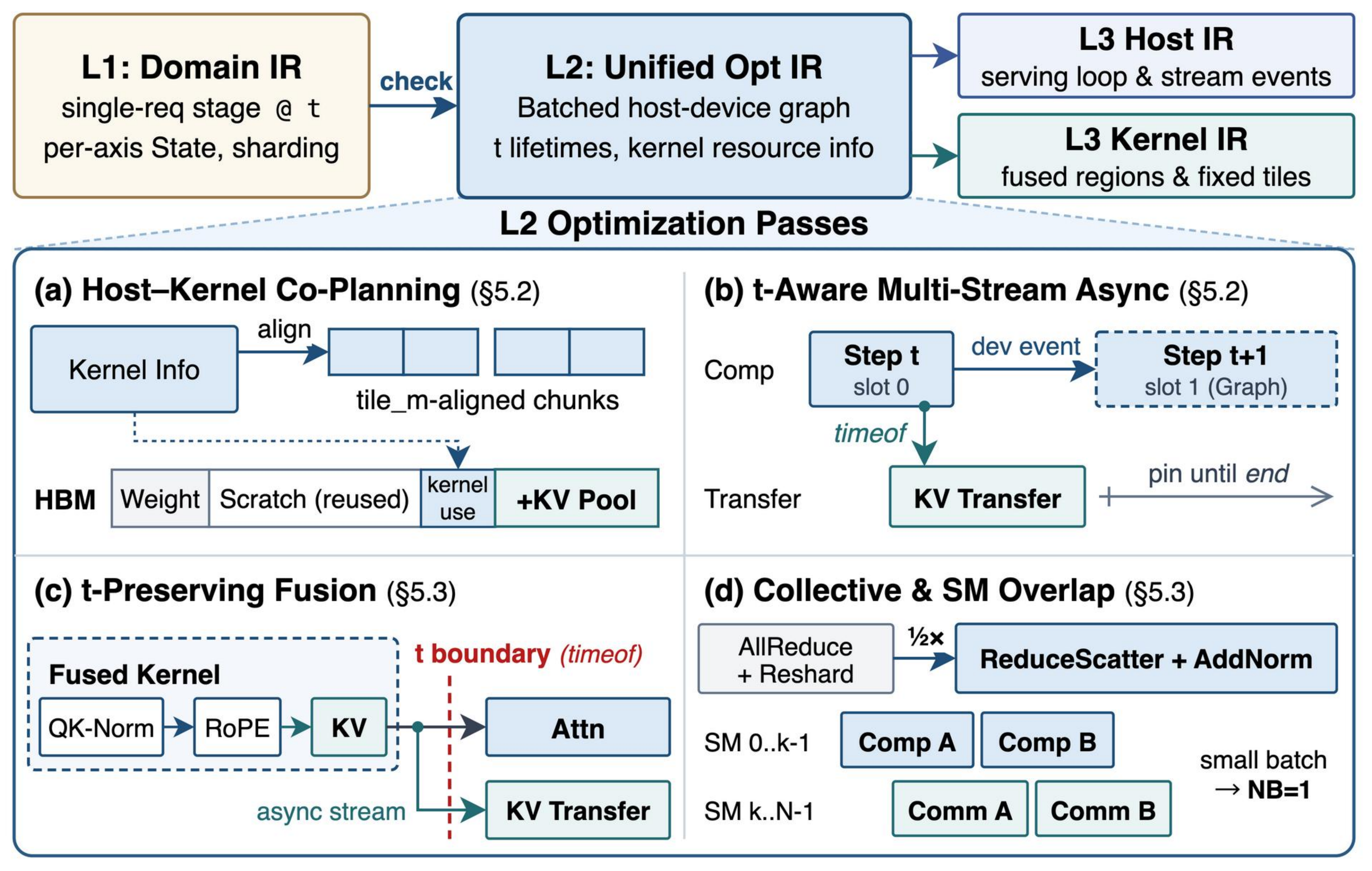}
\caption{Multi-level \project IR and L2 optimization passes.}
\label{fig:compiler-ir}
\end{figure}

\subsection{Three-Layer \project IR}
\label{sec:comp-ir}

\project builds on MLIR~\cite{mlir} and organizes compilation into three progressive IR levels so that well-formedness checking, cross-layer optimization, and target code generation remain decoupled.
This layered design lets engine-level optimization passes be implemented once on a unified representation and generate code for multiple host languages and kernel backends (\cref{fig:compiler-ir}).

Compilation begins by lowering the input Timely module into \emph{L1 (Domain IR)}, which directly captures single-request \texttt{@timely.func} math, \texttt{@timely.flow} request logic, \texttt{@timely.schedule} $t$ annotations, tensor shardings, and \texttt{@timely.hardware} rules.
In L1, each axis of a persistent \texttt{timely.State} (\cref{lst:tau-spec}, Lines~1--2) retains its declared storage format independently of model math.
Fixed dimensions use contiguous \texttt{dense} arrays, while \texttt{singleton} assigns one stable slot per active request, serving both request axes of \KVC states and per-request recurrent states.
Sequence axes select unpadded \texttt{ragged} ranges, \texttt{paged(B)} block pools with prefix reuse, circular \texttt{ring} windows, or expert-\texttt{grouped} buckets.

After the well-formedness check (\cref{sec:tau-semantics}), L1 lowers into \emph{L2 (Unified Optimization IR)}.
L2 expands single-request math, state formats, and request flows into multi-request batched operations, placing host control, state addressing, cross-device communication, and GPU operator regions in one graph annotated with $t$ timing relations.
During planning, L2 keeps repeated model layers compact in the IR and queries resource descriptions (tile sizes and workspace bounds) from the kernel backend without compiling GPU binaries.
This gives host planning exact kernel resource needs while keeping compilation and well-formedness checking scaling cleanly with model depth rather than exploding on large models (\cref{sec:eval-compile}).

Once L2 finalizes the schedule, memory plan, synchronization events, and fusion boundaries, it lowers into \emph{L3}, which splits into a target-independent \emph{Host IR} and a \emph{Kernel IR}.
Host IR expresses the serving loop over pre-allocated buffers, shared request and page metadata, and explicit stream and event operations.
Before code emission, L3 statically checks that the steady-state serving loop performs no dynamic memory allocations, after which target emitters generate standalone C++, Python, or Rust host runtimes.
In parallel, Kernel IR represents each fused operator region with fixed tile and precision parameters, lowering either directly through Triton's intermediate representation (TTIR)~\cite{triton} or into high-level kernel programs such as TileLang~\cite{tilelang} Python code.

\subsection{Joint Host-Kernel Planning}
\label{sec:comp-coopt}

\noindent\textbf{Single-Table State and Co-Planning.}
Unlike two-layer engines that duplicate request and block-table state across a fixed scheduler-runner boundary (\cref{sec:bg-boundaries}), L2 compiles \texttt{@timely.flow} and \texttt{timely.State} into one shared table pre-allocated once for the configured concurrency limit.
This table holds only compact request and page-table metadata while physical \KVC pages remain dynamically shared across requests in the paged pool with preemption under peak load.
Request admission, batch selection, and page tracking update only active rows in place, so host memory stays small and per-step CPU work scales with the active batch as request concurrency grows without dynamic allocations or cross-layer copies.
L2 also collapses per-layer metadata packing into one CPU pass and one contiguous host-to-GPU upload, transfers only page-table entries modified since the previous step, and strips unused fields and branches, so per-step host dispatch cost stays independent of model depth.
Because L2 holds both host control and kernel resource descriptions, scheduling and memory planning inform each other (\cref{fig:compiler-ir}a).
The compiler passes kernel tile sizes into host batch formation so prefill chunks align to tile multiples and avoid partly empty GPU thread blocks, and inserts a host token-count check to switch execution plans across batch sizes without GPU synchronization.
For memory, L2 lets temporary tensors with non-overlapping lifetimes share one pre-allocated scratch space and bounds operator workspaces and CUDA Graph pools at compile time so that more physical HBM remains available for the \KVC pool at startup (\cref{sec:implementation}).

\noindent\textbf{$t$-Driven Streams and Ring Buffers.}
L2 further uses $t$ timing relations to synthesize asynchronous multi-stream execution and cross-step buffer management automatically (\cref{fig:compiler-ir}b).
From launch (\texttt{at}), readiness (\texttt{timeof}), and completion (\texttt{end}) relations, the compiler assigns concurrent compute, communication, and copy tasks to separate GPU streams, orders tasks by phase within each stream, and inserts cross-stream wait events only where an order is not already guaranteed by same-stream execution or an earlier dependency.
Decode steps with fixed buffer addresses and no host waits are automatically extracted for CUDA Graph~\cite{cudagraph} capture and replay, which eliminates per-layer kernel launch overhead as models grow deeper.
Across concurrent steps and streams, L2 counts how many versions of each buffer can be live at once from write launch to the last reader's \texttt{end} to choose single- or multi-slot ring buffers.
Under one-step lookahead, for example, L2 generates a two-slot buffer where step $t+1$ launches before step $t$ finishes and reads step $t$'s sampled token directly from the alternate GPU slot via a device event, while the host waits for step $t$'s result and reuses its CPU slot only after submitting step $t+1$.
Physical \KVC pages used by asynchronous kernels or PD transfers remain protected and return to the free pool only after all accessing tasks reach \texttt{end}.

\subsection{Fusion and Collective Overlap}
\label{sec:comp-codegen}

\noindent\textbf{$t$-Preserving Operator Fusion.}
Within GPU execution regions, L2 optimizes operators across the model while preserving $t$ visibility guarantees (\cref{fig:compiler-ir}c).
Along sequential chains, L2 fuses consecutive memory-bound operations (including normalization, residual addition, positional encoding, activations, \KVC writes, and greedy sampling) across logical phases into single custom kernels that keep intermediate values in registers.
Fusion stops only at matrix-multiplication or attention boundaries, explicit precision casts, or intermediate values observed externally through \texttt{timeof}.
Independent operations at the same phase that share an input, such as parallel attention or feed-forward projections, are merged into one wider matrix multiplication to improve GPU utilization.

\noindent\textbf{Collective Rewrites and Adaptive Overlap.}
Across multiple GPUs, L2 compiles one rank-parameterized engine over the declared device mesh instead of generating separate code per GPU, so compile time, binary size, and per-rank host control overhead stay flat as the GPU count grows.
Using tensor shardings and \texttt{@timely.hardware} link and contention rules (\cref{fig:compiler-ir}d), L2 optimizes collective communication together with surrounding computation.
Algebraic rewrites~\cite{unity} cancel redundant back-and-forth reshardings and replace an \texttt{AllReduce} followed by dropping unused sequence slices with a single \texttt{ReduceScatter}~\cite{megatron_sp} that halves link traffic.
Where fusion boundaries allow, L2 also fuses downstream residual addition and normalization immediately after the collective to avoid an extra HBM round trip.
To decide whether overlapping remaining communication pays off without compiling GPU binaries, L2 feeds backend tile and workspace descriptions together with \texttt{@timely.hardware} compute, HBM, link-bandwidth, and contention rules into an analytical cost model.
Across candidate token counts, this model compares single-batch (\texttt{NB=1}) step time against SM-partitioned microbatch (\texttt{NB=2}) time to pick both the static execution plan and the host token-count threshold for switching.
On compute-heavy setups over fast NVLink links, the compiler keeps full-SM \texttt{NB=1} execution so reserving SMs never slows matrix multiplication.
On communication-heavy MoE or PCIe setups, it co-generates \texttt{NB=1} and staggered \texttt{NB=2} paths over pre-initialized full-SM and partitioned streams sharing weights, single-table state, and scratch buffers, so the host token-count check (\cref{sec:comp-coopt}) selects a path each step and orders transitions via a GPU wait event without reallocation or host blocking.

\section{Implementation}
\label{sec:implementation}

\project pairs a Python~3.12 syntax-tree frontend with a native C++20 compiler built on LLVM and MLIR~\cite{mlir}.
The Python frontend parses \texttt{@timely.func}, \texttt{timely.State}, \texttt{@timely.flow}, \texttt{@timely.schedule}, and \texttt{@timely.hardware} declarations into an L1 module without executing model bodies or making scheduling decisions.
Inside the C++20 core, TableGen dialects represent the three IR layers (\cref{sec:comp-ir}) while reusing MLIR's side-effect interfaces, liveness analysis, and Presburger integer-relation solver to check $t$ ordering and linear state-slice well-formedness on L1 before lowering to L2.

\begin{figure*}[!t]
\centering
\includegraphics[width=\textwidth]{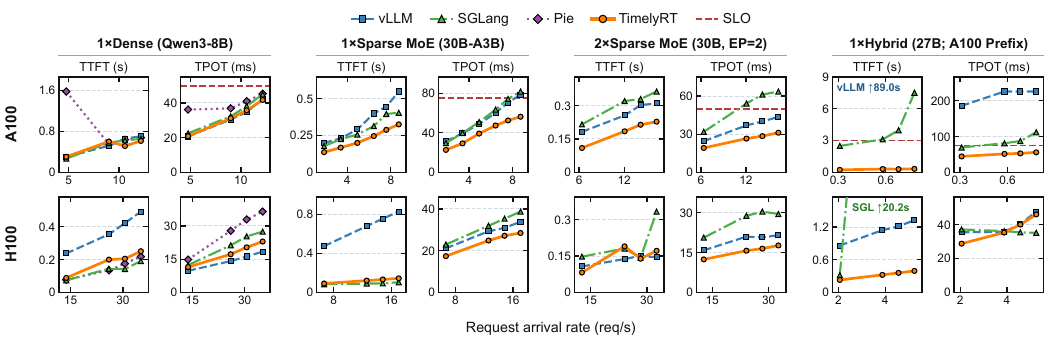}
\caption{Online p95 TTFT (left) and p95 TPOT (right) versus arrival rate across representative A100 (top) and H100 (bottom) setups under matched HBM caps on ShareGPT (Prefix-Agent on $1\times\text{A100}$ Hybrid for hybrid prefix reuse).}
\label{fig:eval-e2e-grid}
\end{figure*}

From checked L3 Host IR, \project's target traversal emitters lower standalone host runtimes to Python, C++, and memory-safe Rust.
From L3 Kernel IR, the GPU backend lowers fused regions through two Triton~\cite{triton} routes, emitting ahead-of-time Triton MLIR (\texttt{.ttir}) compiled directly to \texttt{.cubin} binaries alongside executable \texttt{@triton.jit} Python source, while TileLang~\cite{tilelang} serves as an alternative high-level kernel target.
During L2 planning and cost-model search, backend \texttt{describe} callbacks return tile sizes and temporary workspace formulas without compiling GPU binaries, while final binary compilation checks that hardware register and shared-memory usage match the planned budget.

Every component that depends on model structure, per-axis state formats, batching, preemption, or multi-stream synchronization is generated by the compiler.
At the lower GPU boundary, generated engines compose custom fused kernels with cuBLAS for matrix multiplication, NCCL for collective communication and cross-GPU \KVC transfers, and CUDA Green Contexts for driver-level SM partitioning.
At the upper boundary, input and output queues connect to standalone HTTP, tokenizer, and C++ sampling utilities so compiled engines run without importing \texttt{vllm} or external serving frameworks at runtime.

\noindent\textbf{AI-Assisted Development.}
We used Codex and Google Antigravity for coding assistance during implementation, while all core abstractions, formal $t$ semantics, three-layer \project IR design, and co-optimization insights were conceived and verified by the authors.

\section{Evaluation}
\label{sec:evaluation}

\subsection{Experimental Setup}
\label{sec:eval-setup}

We run on $1\text{--}2\times\text{H100}$ (80\,GB HBM3, 900\,GB/s NVLink4), $1\text{--}4\times\text{A100}$ (80\,GB HBM2e), and $1\text{--}2\times\text{RTX 4090}$ (24\,GB GDDR6X) servers across 12-link NVLink (NV12), single-switch PCIe (PXB), dual-socket PCIe (SYS), and non-peer-to-peer PCIe (NODE).
Models span BF16 dense Qwen3-8B~\cite{qwen3}, host-bound Qwen3-0.6B~\cite{qwen3}, sparse MoE Qwen3-30B-A3B~\cite{qwen3}, and three-state hybrid Qwen3.5-27B.
Workloads cover multi-turn ShareGPT~\cite{sharegpt}, Prefix-Agent (shared 4K--8K tool prefixes), a 120\,s BurstGPT~\cite{burstgpt} surge ($1.2\to5.8$\,req/s), and mixed 1P1D traffic (8K--16K prefill, 512-token decode).
We compare against vLLM~v0.14.1~\cite{vllm} and SGLang~v0.5.8.post1~\cite{sglang} with continuous batching, chunked prefill~\cite{sarathi}, prefix caching, asynchronous scheduling, and decode CUDA Graphs~\cite{cudagraph}, plus Pie~v0.4.0~\cite{pie} and \texttt{megakernel-zoo}~\cite{megakernel_zoo} on single-GPU Qwen3-8B.
For Qwen3.5-27B, vLLM~v0.14.1 implementation disables hybrid prefix caching, whereas SGLang~v0.5.8.post1 supports hybrid RadixAttention.
Each group matches post-warmup physical GPU memory within $\pm 256$\,MiB and sweeps Poisson arrival rates from $0.25$ to $1.15\times$ vLLM's saturated rate ($Q_{\max}$) under greedy decoding.
We report median output throughput, p95 time-to-first-token (TTFT), and p95 time-per-output-token (TPOT).

\subsection{Engine Generation and End-to-End Serving}
\label{sec:eval-e2e}

\begin{table}[!t]
\centering
\caption{Representative deployments: user-written Timely lines of code (LoC), generated C++20 and Triton LoC, and warm/cold build times.}
\label{tab:eval-compile}
\footnotesize
\setlength{\tabcolsep}{3.0pt}
\resizebox{\columnwidth}{!}{
\begin{tabular}{l rrr r r}
\toprule
 & \multicolumn{3}{c}{\textbf{Timely Spec (LoC)}} & \textbf{Generated} & \textbf{Build (s)} \\
\cmidrule(lr){2-4}
\textbf{Deployment} & \textbf{Model} & \textbf{Flow} & \textbf{HW} & \textbf{Host+Krn} & \textbf{Warm / Cold} \\
\midrule
Qwen3-8B ($1\times\text{H100}$) & 90 & 36 & 23 & 6,061+1,679 & 15.1 / 31.6 \\
Qwen3-8B ($2\times\text{H100}$, TP=2) & \emph{reused} & 37 & \emph{reused} & 14,473+1,679 & 22.5 / 49.0 \\
Qwen3-30B-A3B ($2\times\text{H100}$, EP=2) & 88 & 36 & \emph{reused} & 6,534+1,822 & 21.5 / 42.7 \\
Qwen3.5-27B ($1\times\text{H100}$) & 66 & 24 & \emph{reused} & 6,224+1,063 & 17.6 / 23.7 \\
\bottomrule
\end{tabular}
}
\end{table}

\noindent\textbf{Specification and Porting Effort.}
Across all 20 deployments (\cref{tab:eval-compile}), \project compiles 113--150 lines of Timely into 6.8K--16.2K lines of standalone C++20 and Triton code in 13.2--22.5\,s warm builds (23.7--50.1\,s cold).
Separating model math, request flow, and hardware rules confines changes to one or two files, so adding TP=2 overlap to Qwen3-8B takes one line and moving from H100 NVLink to A100 PCIe swaps only the 23-line \texttt{@timely.hardware} file.
Across the four porting tasks in \cref{fig:intro-headline}a, vLLM and SGLang require coordinated edits across 7--18 files and 3--5 runtime layers and \texttt{megakernel-zoo} requires rewriting its 3,653-line CUDA kernel, whereas \project cuts porting code by 23--55$\times$ across hybrid states (T1), streaming 1P1D (T2), TP/EP scaling (T3), and GPU retargeting (T4).

\begin{table}[!t]
\centering
\caption{Geometric-mean \project ratios vs.\ vLLM\,/\,SGLang across all 24 online serving cells (12 single- and two-GPU setups on ShareGPT and Prefix-Agent; $\text{Tput}>1\times$ and $\text{TTFT},\text{TPOT}<1\times$ are better).}
\label{tab:eval-e2e-matrix}
\footnotesize
\setlength{\tabcolsep}{2.4pt}
\resizebox{\columnwidth}{!}{
\begin{tabular}{l ccc ccc}
\toprule
 & \multicolumn{3}{c}{\textbf{ShareGPT (vs.\ vLLM / SGL)}} & \multicolumn{3}{c}{\textbf{Prefix-Agent (vs.\ vLLM / SGL)}} \\
\cmidrule(lr){2-4}\cmidrule(lr){5-7}
\textbf{Group (\#)} & \textbf{Tput$\uparrow$} & \textbf{TTFT$\downarrow$} & \textbf{TPOT$\downarrow$} & \textbf{Tput$\uparrow$} & \textbf{TTFT$\downarrow$} & \textbf{TPOT$\downarrow$} \\
\midrule
Dense 8B (4) & 0.97/0.99 & 0.87/0.92 & 1.18/0.91 & 1.05/0.97 & 0.83/1.22 & 0.96/1.15 \\
MoE 1$\times$GPU (2) & \textbf{1.08/1.06} & \textbf{0.32}/1.06 & \textbf{0.78/0.71} & \textbf{1.10}/1.02 & \textbf{0.72}/1.50 & \textbf{0.91}/1.00 \\
MoE 2$\times$GPU (4) & \textbf{1.14/1.15} & 0.99/\textbf{0.68} & \textbf{0.80/0.57} & 1.03/0.98 & \textbf{0.69/0.82} & \textbf{0.84/0.91} \\
Hybrid 27B (2) & 1.03/\textbf{1.23} & \textbf{0.48/0.12} & 0.97/1.12 & \textbf{1.39}/1.02 & \textbf{0.05/0.34} & \textbf{0.47/0.88} \\
\midrule
\textbf{All 12 (GM)} & \textbf{1.05/1.09} & \textbf{0.70/0.60} & \textbf{0.93/0.77} & \textbf{1.10}/0.99 & \textbf{0.47/0.90} & \textbf{0.81}/1.00 \\
\bottomrule
\end{tabular}
}
\end{table}

\begin{figure}[!t]
\centering
\includegraphics[width=\columnwidth]{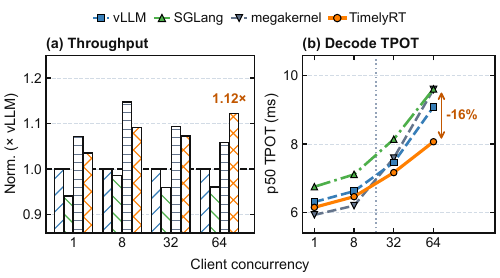}
\caption{Output throughput normalized to vLLM (a) and median decode TPOT (b) on $1\times\text{H100}$ Qwen3-8B (256 input, 256 output tokens) across concurrencies 1--64 vs.\ \texttt{megakernel-zoo}.}
\label{fig:eval-megakernel}
\end{figure}

\noindent\textbf{Dense Parity and Megakernel Trade-off.}
On compute-bound dense Qwen3-8B (\cref{fig:eval-e2e-grid,tab:eval-e2e-matrix}), where cuBLAS GEMMs dominate runtime, \project matches vLLM and SGLang within 3\% output throughput and outperforms Pie by 1.15--1.22$\times$ on single-GPU ShareGPT.
Using larger tile-aligned prefill chunks halves $1\times\text{H100}$ ShareGPT peak p95 TTFT against vLLM to 0.25\,s while keeping mixed-step decode TPOT and shared-prefix TTFT well below SLOs.
Against \texttt{megakernel-zoo}'s handwritten Hopper megakernel (\cref{fig:eval-megakernel}), \project stays within 3.7\% median decode TPOT at concurrency~1 and leads at concurrency~64 with 1.06$\times$ higher throughput (1.12$\times$ vLLM) and 16\% lower TPOT because it retains cuBLAS GEMMs alongside chunked prefill, prefix caching, and dynamic preemption.

\noindent\textbf{Sparse MoE Scaling.}
Gains widen on Qwen3-30B-A3B as expert routing and collectives expose cross-layer overhead in general-purpose engines (\cref{fig:eval-e2e-grid,tab:eval-e2e-matrix}).
Sharing activation buffers, grouping expert GEMMs, and fusing post-collective normalization give \project 1.08--1.19$\times$ vLLM and 1.05--1.23$\times$ SGLang throughput across all six single- and two-GPU ShareGPT setups while cutting p95 TPOT by 26--51\% against SGLang.

\noindent\textbf{Three-State Hybrid Serving.}
On Qwen3.5-27B, \project assigns per-request single-slot and \texttt{ring(4)} buffers to the 48 \texttt{GatedDeltaNet} layers and paged blocks only to the 16 full-attention layers, which eliminates uniform block padding and supports on-GPU prefix snapshots.
On $1\times\text{H100}$ ShareGPT, this layout cuts peak p95 TTFT by 3.4$\times$ against vLLM to 0.39\,s and achieves 1.43$\times$ SGLang throughput.
On $1\times\text{A100}$ Prefix-Agent, where vLLM lacks recurrent prefix snapshots and SGLang enables hybrid RadixAttention, \project reaches 1.04$\times$ SGLang throughput while halving peak p95 TPOT (55.9 vs.\ 111.9\,ms) and holding peak p95 TTFT to 0.32\,s compared with 7.51\,s in SGLang.

\subsection{Hardware Adaptation, Bursts, and Streaming}
\label{sec:eval-comm}

\begin{figure}[!t]
\centering
\includegraphics[width=\columnwidth]{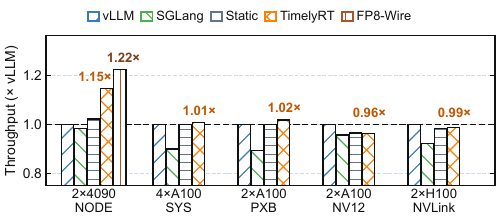}
\caption{Online ShareGPT throughput normalized to vLLM on Qwen3-8B across five multi-GPU interconnects ordered by bandwidth (Static: unfused single-plan baseline).}
\label{fig:eval-comm-topo}
\end{figure}

\begin{figure}[!t]
\centering
\includegraphics[width=\columnwidth]{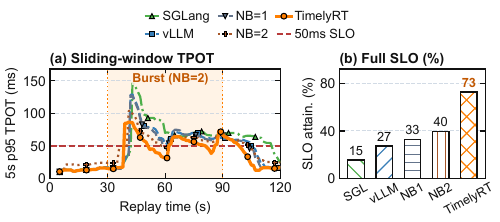}
\caption{120\,s BurstGPT replay on $2\times\text{RTX 4090}$ (Qwen3-8B TP=2): (a)~5\,s p95 TPOT under \texttt{NB=1}/\texttt{NB=2} switching and (b)~50\,ms TPOT SLO attainment.}
\label{fig:eval-burst}
\end{figure}

\noindent\textbf{Cross-Interconnect Adaptation and Burst Switching.}
Swapping only the 23-line \texttt{@timely.hardware} file adapts Qwen3-8B across five multi-GPU interconnects (\cref{fig:eval-comm-topo}).
On the three bandwidth-limited PCIe topologies, \project compiles SM-partitioned two-microbatch overlap (\texttt{NB=2}) to hide 73.2--87.6\% of exposed AllReduce time, reaching 1.15$\times$ vLLM throughput on $2\times\text{RTX 4090}$ (1.22$\times$ with FP8 wire compression), whereas on NVLink setups it keeps full-SM \texttt{NB=1} with P2P collective fusion to avoid GEMM slowdown and cut $2\times\text{H100}$ p95 TTFT by 29.8\%.
Under the BurstGPT traffic surge (\cref{fig:eval-burst}a), static \texttt{NB=2} pays a 19\% duplicate weight-read penalty during low-traffic valleys, whereas static \texttt{NB=1} stalls on exposed collectives during the peak.
Switching between \texttt{NB=1} and \texttt{NB=2} per step at 256 active tokens without host blocking avoids both penalties and reaches 72.6\% 50\,ms TPOT SLO attainment (+33--57 points over baselines, \cref{fig:eval-burst}b).

\begin{figure}[!t]
\centering
\includegraphics[width=\columnwidth]{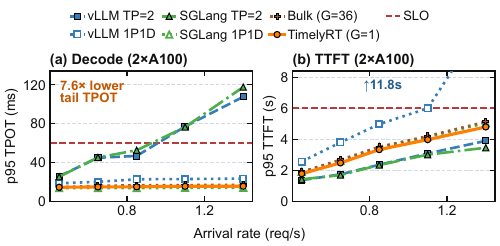}
\caption{Two-GPU 1P1D disaggregation on $2\times\text{A100}$ PXB (Qwen3-8B) under mixed 8K--16K prefill and 512-token decode traffic: (a)~decode p95 TPOT and (b)~prefill p95 TTFT.}
\label{fig:eval-1p1d}
\end{figure}

\noindent\textbf{Streaming 1P1D Disaggregation.}
From a one-line \texttt{timeof}/\texttt{end} schedule edit (\cref{lst:tau-schedule}), \project compiles layer-wise \KVC streaming ($G{=}1$) that overlaps cross-GPU transfers with trailing prefill layers and cuts exposed handoff wait to 0--1.6\,ms.
On $2\times\text{A100}$ PXB, this streaming pipeline holds decode p95 TPOT flat at 14.5--15.6\,ms (7.6$\times$ below colocated SGLang and 34\% below vLLM 1P1D, \cref{fig:eval-1p1d}a) and eliminates vLLM 1P1D's 11.8\,s prefill barrier spike (\cref{fig:eval-1p1d}b).
Overall, \project delivers 1.19$\times$ vLLM 1P1D throughput and sustains 1.33--1.45$\times$ higher request rates under the 60\,ms TPOT SLO than colocated TP=2.

\subsection{Host and Kernel Co-Planning}
\label{sec:eval-ablation}
\label{sec:eval-micro}

\begin{table}[!t]
\centering
\caption{CUPTI per-step host-to-device (H2D) copies, non-\KVC working memory, and usable \KVC capacity under matched HBM caps ($\pm 256$\,MiB).}
\label{tab:eval-ledger}
\footnotesize
\setlength{\tabcolsep}{3.2pt}
\resizebox{\columnwidth}{!}{
\begin{tabular}{ll r r r l}
\toprule
\textbf{Deployment} & \textbf{System} & \textbf{H2D} & \textbf{Work Mem} & \textbf{KV Toks} & \textbf{Linear Slots} \\
\midrule
\multirow{3}{*}{\makecell[l]{Qwen3-8B\\(4090, 19.7G)}} & vLLM & 6 & 627.7\,MiB & 24.0K & --- \\
 & SGLang & \textbf{1} & 782.9\,MiB & 22.2K & --- \\
 & \project & \textbf{1} & \textbf{270.0\,MiB} & \textbf{25.8K} & --- \\
\midrule
\multirow{3}{*}{\makecell[l]{Qwen3.5-27B\\(A100, 73.0G)}} & vLLM & 13 & 4,683\,MiB & 74.4K & No prefix snap \\
 & SGLang & \textbf{1} & \textbf{2,833\,MiB} & \textbf{173.3K} & 21 slots (page=1) \\
 & \project & 4 & 3,692\,MiB & 165.2K & \textbf{32 + 32 snap} \\
\bottomrule
\end{tabular}
}
\end{table}

\begin{figure}[!t]
\centering
\includegraphics[width=\columnwidth]{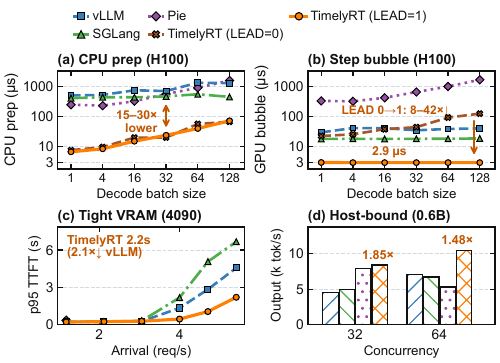}
\caption{Host control and tight-VRAM serving: $1\times\text{H100}$ Qwen3-8B CPU preparation latency (a) and inter-step GPU bubble (b), plus $1\times\text{RTX 4090}$ tight-VRAM 8B p95 TTFT (c) and host-bound 0.6B throughput (d).}
\label{fig:eval-host-micro}
\end{figure}

\noindent\textbf{Single-Table Dispatch and Cross-Step Lookahead.}
Compiling \texttt{@timely.flow} and \texttt{timely.State} into one C++ table removes two-layer state updates and packs per-step metadata into a single H2D copy on dense models (\cref{tab:eval-ledger}), cutting $1\times\text{H100}$ decode CPU preparation to 7--71\,$\mu$s (15--30$\times$ faster than baselines at $B{=}32$, \cref{fig:eval-host-micro}a).
Without lookahead (\texttt{LEAD=0}), the host still waits for step $t$ to finish before uploading metadata and launching step $t{+}1$, which leaves a 22--123\,$\mu$s GPU bubble (\cref{fig:eval-host-micro}b).
With \texttt{LEAD=1}, two-slot buffers let the host submit step $t{+}1$ while step $t$ runs and pass step $t$'s sampled token directly on the GPU, which shrinks the bubble to a flat 2.9\,$\mu$s (6.1--14$\times$ below the 18--41\,$\mu$s gaps in asynchronous vLLM and SGLang).
Asynchronous scheduling in baselines hides host cost only while GPU execution outlasts Python scheduling.
Once steps drop below 3\,ms on Qwen3-0.6B with stop-string checks (\cref{fig:eval-host-micro}d), Python scheduling stalls the GPU, whereas \project reaches 1.85$\times$ vLLM (1.69$\times$ SGLang) throughput at concurrency~32 and 1.48$\times$ at~64.

\noindent\textbf{Memory Budgeting and Tile Alignment.}
Sharing non-overlapping activation scratch and bounding workspaces and CUDA Graph pools cuts non-\KVC working memory on RTX~4090 by 57.0--65.5\% (\cref{tab:eval-ledger}), which cuts ShareGPT preemptions from 52 to 33 and lowers peak p95 TTFT by 2.1--3.0$\times$ (\cref{fig:eval-host-micro}c).
On Qwen3.5-27B, co-planning per-axis state pools provides 2.22$\times$ vLLM's attention \KVC capacity alongside 32 active and 32 snapshot linear slots without the \texttt{page=1} metadata overhead that caps SGLang at 21 slots.
Feeding kernel tile sizes into host chunking avoids partial trailing thread-block waves and lifts mixed-step $1\times\text{H100}$ Qwen3-8B throughput by 10.0\% (up to 45.1\% at wave boundaries).

\begin{figure}[!t]
\centering
\includegraphics[width=\columnwidth]{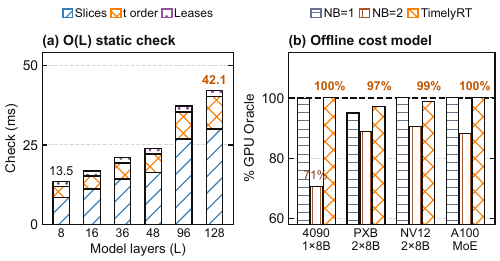}
\caption{Well-formedness checking and plan selection: (a)~$O(L)$ static check time across model depths $L{=}8\text{--}128$ and (b)~analytical cost-model throughput as a percentage of exhaustive 24-candidate GPU sweeps.}
\label{fig:eval-verify}
\end{figure}

\subsection{Static Checking, Fusion, and Lowering}
\label{sec:eval-compile}

\noindent\textbf{Well-Formedness Check and Schedule Search.}
Checking $t$ ordering, Presburger state slices, and \texttt{end}-based page reclamation (\emph{Leases} in \cref{fig:eval-verify}a) scales linearly ($O(L)$) from 13.5 to 42.1\,ms across 8--128 layers and catches all 30 injected concurrency bugs across the four error classes in \cref{sec:tau-semantics} with zero false positives.
Across a 414-schedule search space on $2\times\text{A100}$ PXB, static checks prune 84.1\% of invalid candidates in 1.29\,s and the analytical cost model ranks the 66 valid plans in 2.55\,s, which is 5,382$\times$ faster than empirical compile-and-profile search.
Across four deployments with 24 valid plans each (\cref{fig:eval-verify}b), the cost model finishes in under 1.2\,s per deployment and selects plans within 97.2--100\% of the exhaustive GPU optimum.

\begin{table}[!t]
\centering
\caption{Logical-time ($t$) operator fusion on $1\times\text{A100}$ Qwen3-8B across \texttt{timeof} placement policies (exact token parity).}
\label{tab:eval-tau-fusion}
\footnotesize
\setlength{\tabcolsep}{2.8pt}
\resizebox{\columnwidth}{!}{
\begin{tabular}{l r rr r}
\toprule
 & \textbf{Custom} & \multicolumn{2}{c}{\textbf{Decode p50 (ms)}} & \textbf{1P1D Overlap} \\
\cmidrule(lr){3-4}
\textbf{Schedule Policy} & \textbf{Launches} & \textbf{$B{=}1$} & \textbf{$B{=}32$} & \textbf{Window} \\
\midrule
No cross-$t$ fusion & 364 & 12.28 & 14.69 & 0\% (bulk) \\
Mid-chain \texttt{timeof(k)} & 290 & 12.10 & 14.53 & 99.3\% \\
Layer-end \texttt{timeof(kv)} & \textbf{146} & 11.70 & 14.12 & \textbf{99.5\%} \\
Full $t$ fusion + pack & \textbf{146} & \textbf{11.31} & \textbf{13.30} & --- \\
\bottomrule
\end{tabular}
}
\end{table}

\noindent\textbf{Logical-Time Operator Fusion.}
Evaluating Qwen3-8B on $1\times\text{A100}$ across \texttt{timeof} placement policies confirms that $t$ orders logical visibility without fixing physical kernel boundaries (\cref{tab:eval-tau-fusion}).
When no external branch observes intermediate values, fusing memory-bound chains across $t$ phases cuts custom Triton launches by 59.9\% (364 to 146) and lowers decode latency by up to 9.5\%.
Placing \texttt{timeof(k)} mid-chain splits only the \KVC write chains while keeping earlier residual and activation fusions (290 launches), whereas publishing \texttt{timeof(kv)} at layer completion for 1P1D streaming retains all custom fusions and exposes 99.5\% of prefill execution for overlapped transfer.

\noindent\textbf{Multi-Target Lowering.}
Lowering one unchanged Qwen3-8B Timely module through L3 Host IR to Python, C++20, and memory-safe Rust on $1\times\text{RTX 4090}$ produces identical greedy token sequences, with C++20 and Rust reaching the same 1.02\,$\mu$s \texttt{LEAD=1} inter-step gap and 1,503\,tok/s decode throughput at $B{=}32$.
On the device side, ahead-of-time \texttt{.ttir} to \texttt{.cubin} kernel compilation matches Python \texttt{@triton.jit} outputs while reducing kernel launch latency by 2.65--3.35$\times$.

\section{Related Work}
\label{sec:related}

\noindent\textbf{LLM Serving Runtimes and GPU Sharing.}
General-purpose~\cite{orca, vllm, sglang, sarathi, trtllm, bian2027tokencake, tokendance, tokensimv3} and disaggregated~\cite{distserve, mooncake, splitwise, loongserve, megascale_infer, llumnix} engines separate scheduling from GPU execution behind a fixed boundary.
Pool allocators~\cite{marconi, vattention, jenga}, control-plane extensions~\cite{pie, albireo, blink}, and GPU-sharing layers~\cite{orion, tally, lithos, pod_attention} optimize individual components without co-compiling single-table host control, per-axis state pools, and multi-stream kernels.

\noindent\textbf{Compiled Runtimes and Megakernels.}
MeshRT~\cite{meshrt} compiles wafer-scale SRAM event tables downstream of operator compilation without shared-HBM budgeting or host-GPU coordination.
Superoptimizers and megakernels~\cite{mirage, megakernel_zoo, mpk, eventtensor} fuse multi-layer execution into one resident GPU kernel, sacrificing vendor libraries such as cuBLAS and dynamic page preemption at concurrency.

\noindent\textbf{ML Compilers, Overlap, and Timing Checks.}
Format-decoupled languages~\cite{halide, taco, finch, exo2}, graph compilers~\cite{pytorch2, tvm, relax, mlcllm, welder}, and kernel DSLs~\cite{triton, tilelang, thunderkittens, flashinfer, flashattention3} compile stateless steps or single operators.
Distributed compilers and overlap schedulers~\cite{unity, centauri, flux, tilelink, triton-dist, nanoflow, bullet, syncopate} optimize collectives or SM sharing outside a unified host-device IR, while prior timing checkers target circuits~\cite{esterel, filament}, single kernels~\cite{gpuverify, taulang, tawa, pipelink}, or raw CUDA streams~\cite{streamalloc} without persistent page lifetimes.
\project lifts logical time ($t$) to the engine level, separating readiness (\texttt{timeof}) from completion (\texttt{end}) for static safety and cross-layer co-optimization.

\noindent\textbf{Agentic Engine Synthesis.}
Agentic systems~\cite{kernelbench, vibeserve, metainfer, enginetailor, automegakernel} synthesize imperative runtime or kernel code via hours of empirical GPU search without static concurrency checks, whereas \project checks schedule well-formedness in milliseconds and compiles engines in seconds.

\section{Discussion}
\label{sec:discussion}

\noindent\textbf{Engine-Core Scope and Tiered Caching.}
\project targets single-engine core generation across host control, GPU HBM pools, and multi-stream kernels.
Multi-tier prefix offloading across host memory and external storage~\cite{mooncake, lmcache, impress, directkv, flatcake, hbfsucks, tokenstack, normal} sits outside this loop, yet Timely's transport-agnostic \texttt{timely.copy}, \texttt{timeof}, and \texttt{end} primitives let extended \texttt{timely.State} and \texttt{@timely.hardware} rules govern tiered prefetching and eviction under the same static lifecycle checker.

\noindent\textbf{Compiler Abstractions and Recursive Self-Improvement.}
Agentic synthesis of raw C++ and CUDA~\cite{kernelbench, vibeserve, metainfer} still benefits from compiler infrastructure~\cite{tirx}: finite tests cannot rule out multi-stream races, and empirical rebuilds on invalid schedules throttle search.
Separating a stable well-formedness checking and multi-target lowering core (\project IR) from concise strategy expression (Timely) makes \project an effective substrate for \emph{recursive self-improvement} (RSI), letting models explore overlap, pipelining, and state layouts in Timely with millisecond safety pruning and deterministic native compilation.

\section{Conclusion}
\label{sec:conclusion}

We presented \project, a compiler that generates bespoke LLM serving engines from modular model, inference method, and hardware specifications.
Lifting per-axis state formats and explicit logical time ($t$) above individual operators lets one unified IR eliminate the scheduler-runner boundary, co-generating single-table host loops, fused custom kernels, and adaptive overlap schedules while retaining optimized vendor libraries.
Backed by an independent operational semantics, \project checks concurrency and page well-formedness in milliseconds, compiles standalone engines in seconds, and outperforms tuned serving baselines across dense, hybrid, and MoE deployments.

\bibliographystyle{ACM-Reference-Format}
\bibliography{references}

\end{document}